\documentclass[USenglish,a4paper]{article}

\usepackage{babel}
\usepackage[T1]{fontenc}
\usepackage{microtype}

\usepackage{authblk}
\usepackage{amsmath,amsthm,amssymb}
\usepackage{bbm}
\usepackage{mathtools}
\usepackage{thmtools,thm-restate}
\usepackage{xspace}
\usepackage{enumitem}

\newtheorem{theorem}{Theorem}

\newtheorem{lemma}[theorem]{Lemma}
\newtheorem{observation}[theorem]{Observation}

\usepackage[dvipsnames]{xcolor}
\usepackage{todonotes}

\usepackage{graphicx}
\graphicspath{{./figures/}}
\usepackage{caption}
\usepackage{subcaption}
\usepackage{booktabs}
\usepackage{multirow}
\usepackage{tikz}
\usetikzlibrary{arrows.meta,decorations.pathreplacing}

\usepackage{xurl}
\usepackage[hypertexnames=false]{hyperref}
\usepackage[margin=1in]{geometry}
\usepackage[ruled,vlined]{algorithm2e}
\usepackage[capitalize]{cleveref}
\Crefname{observation}{Observation}{Observations}
\Crefname{algocf}{Algorithm}{Algorithms}

\newcommand{\jobs}{\ensuremath{\mathcal{J}}}
\newcommand{\joblist}{\ensuremath{\mathcal{J}}}
\newcommand{\wide}{\ensuremath{\mathcal W}}
\newcommand{\narrow}{\ensuremath{\mathcal N}}

\newcommand{\shelf}{\ensuremath{\mathcal S}}

\newcommand{\eps}{\varepsilon}
\renewcommand{\rho}{\varrho}
\renewcommand{\phi}{\varphi}

\newcommand{\Z}{\ensuremath{\mathbb Z}}

\newcommand{\alg}{\textup{\textsc{Alg}}\xspace}

\newcommand{\ALG}{\textup{\textsc{Alg}}\xspace}
\newcommand{\opt}{\textup{\textsc{Opt}}\xspace}

\newcommand{\ff}{\textup{\textsc{FF}}\xspace}
\newcommand{\aff}{\textup{\textsc{aFF}}\ensuremath{_{1/2}}\xspace}

\newcommand{\cs}{\textup{\textsc{CompleteSets}}\xspace}
\newcommand{\sas}{\textup{\textsc{StacksAndShelves}}\xspace}

\newcommand{\load}{\textup{load}}

\newcommand{\completesets}{K}
\newcommand{\completelarge}{K_L}
\newcommand{\height}{H}
\newcommand{\stackheight}{q}
\newcommand{\cL}{\mathcal L}
\newcommand{\cH}{\mathcal H}

\colorlet{col1}{RoyalBlue} 
\colorlet{col2}{magenta} 
\colorlet{col3}{BlueGreen} 
\colorlet{col4}{LimeGreen} 

\newcommand{\bin}{
  \draw (0,0) rectangle (\w,\h);
  \draw[dotted] ({\w/2},0) -- ({\w/2},\h);
  \draw[dotted] ({\w/3},0) -- ({\w/3},\h);
  \draw[dotted] ({2*\w/3},0) -- ({2*\w/3},\h);
}

\newcommand{\itemL}[4]{
  \begin{scope}[shift={#1}]
    \draw[#2, thick, opacity=0.5, fill=#2!50!white]
      (0,0) rectangle (#3,\h);
    \draw[#2, thick, fill=#2!50!white]
      (0,0) rectangle (#4,\h);
  \end{scope}
}

\newcommand{\itemR}[4]{
  \begin{scope}[shift={#1}]
    \draw[#2, thick, opacity=0.5, fill=#2!50!white]
      (0,0) rectangle (#3,\h);
    \draw[#2, thick, fill=#2!50!white]
      ({#3-#4},0) rectangle (#3,\h);    
  \end{scope}
}

\newcommand{\smallItemL}[1]{
  \itemL{#1}{col1}{\w/\u}{\w/\lval}
}
\newcommand{\smallItemR}[1]{
  \itemR{#1}{col1}{\w/\u}{\w/\lval}
}

\newcommand{\largeItemL}{
  \itemL{(0,0)}{col3}{2*\w/3}{\w/2}
}

\newcommand{\largeItemR}{
  \itemR{(\w/3,0)}{col3}{2*\w/3}{\w/2}
}

\newcommand{\smallBinPair}[2]{
\foreach \i in {0,...,#1} {
  \smallItemL{({\i*\w/\u},0)}
}
\foreach \i in {0,...,#2} {
  \smallItemR{({\w-(\i+1)*\w/\u},0)}
}
\bin
}

\newcommand{\smallBinPairWithLarge}[1]{
\foreach \i in {0,...,#1} {
  \smallItemL{({\i*\w/\u},0)}
}
\largeItemR
\bin

\begin{scope}[shift={(0,{-1.5*\h})}]
\foreach \i in {0,...,#1} {
  \smallItemR{({\w-(\i+1)*\w/\u},0)}
}
\largeItemL
\bin
\end{scope}
}

\newcommand{\completeSetLargeItems}{
    \largeItemL
    \bin
\begin{scope}[shift={(0,{-1.5*\h})}]
    \largeItemR
    \bin
\end{scope}
}

\newcommand{\inputSizeCalculation}[4]{
\pgfmathsetmacro{\w}{4}  
\pgfmathsetmacro{\h}{0.5}
\pgfmathtruncatemacro{\uInt}{#1} 
\pgfmathtruncatemacro{\lInt}{\uInt+1} 

\pgfmathtruncatemacro{\numHalfBins}{#2}
\pgfmathtruncatemacro{\numTypeOneBins}{#3}
\pgfmathsetmacro{\u}{\uInt}
\pgfmathsetmacro{\lval}{\lInt}
\pgfmathtruncatemacro{\numItemsFattL}{ceil(\uInt/2)}
\pgfmathtruncatemacro{\numItemsFattR}{floor(\uInt/2)}
\pgfmathtruncatemacro{\numItemsThin}{floor(\uInt/3)}

\pgfmathtruncatemacro{\largeBins}{#4-#2}
}

\newcommand{\completeSetSmallItemsWithoutLarge}[3]{%
\inputSizeCalculation{#1}{#2}{#3}{0}

\ifnum#2>0\relax
  \foreach \j in {1,...,#2} {
    \begin{scope}[shift={(0,{-1.5*(\j-1)*\h})}]
      \smallBinPair
        {\numexpr\numItemsThin-1\relax}
        {\numexpr\numItemsThin-1\relax}
    \end{scope}
  }
\fi

\ifnum#3>0\relax
  \foreach \j in {1,...,#3} {
    \begin{scope}[shift={(0,{-1.5*(#2+\j-1)*\h})}]
      \smallBinPair
        {\numexpr\numItemsFattL-1\relax}
        {\numexpr\numItemsFattR-1\relax}
    \end{scope}
  }
\fi
}

\newcommand{\completeSetSmallItemsWithLarge}[4]{%
\inputSizeCalculation{#1}{#2}{#3}{#4}

\ifnum#2>0\relax
  \foreach \j in {1,...,#2} {
    \begin{scope}[shift={(0,{-1.5*(\j-1)*\h})}]
      \smallBinPair
        {\numexpr\numItemsThin-1\relax}
        {\numexpr\numItemsThin-1\relax}
    \end{scope}
  }
\fi

\ifnum#3>0\relax
  \foreach \j in {1,...,#3} {
    \begin{scope}[shift={(0,{-1.5*(#2+\j-1)*\h})}]
      \smallBinPair
        {\numexpr\numItemsFattL-1\relax}
        {\numexpr\numItemsFattR-1\relax}
    \end{scope}
  }
\fi

\ifnum#4>0\relax
  \foreach \j in {1,...,#4} {
    \begin{scope}[shift={(0,{-1.5*(#2+#3+2*(\j-1))*\h})}]
      \completeSetLargeItems
    \end{scope}
  }
\fi
}

\newcommand{\smallItemSetFullBins}[4]{%
\inputSizeCalculation{#1}{#2}{#3}{#4}

\ifnum#2>0\relax
  \foreach \j in {1,...,#2} {
    \begin{scope}[shift={(0,{-1.5*2*(\j-1)*\h})}]
      \smallBinPairWithLarge
        {\numexpr\numItemsThin-1\relax}
    \end{scope}
  }
\fi

\ifnum#3>0\relax
  \foreach \j in {1,...,#3} {
    \begin{scope}[shift={(0,{-1.5*(2*#2+\j-1)*\h})}]
      \smallBinPair
        {\numexpr\numItemsFattL-1\relax}
        {\numexpr\numItemsFattR-1\relax}
    \end{scope}
  }
\fi

\ifnum\largeBins>0\relax
  \foreach \j in {1,...,\largeBins} {
    \begin{scope}[shift={(0,{-1.5*(2*#2+#3+2*(\j-1))*\h})}]
      \completeSetLargeItems
    \end{scope}
  }
\fi
}

\def\stripguides{%
    \foreach \x in {2,3,4}
    \draw[slot guide] (\x,0) -- (\x,3.16);}
\def\stripwalls{%
    \draw[strip wall] (0,3.16) -- (0,0) -- (6,0) -- (6,3.16);}
  \def\itemstack#1#2#3#4{%
\foreach \fraction/\itemtop
    [remember=\itemtop as \itembase (initially 0)] in {#4} {
  \path[fill=#3!30!white,draw=#3,line width=.35pt]
    (#1,\itembase) rectangle ({#1+(#2)*\fraction},\itemtop);
}}
\def\blueBottomLeft{\itemstack{0}{2}{col1}{.82/.78,1/1.66,.89/2.22,.76/2.87}}
\def\blueBottomMiddle{\itemstack{2}{2}{col1}{.93/1.08,.79/2.02,1/3}}
\def\blueBottomRight{\itemstack{6}{-2}{col1}{.78/.55,.91/1.13,1/1.72,.84/2.21,.96/2.76}}
\def\blueMiddleLeft{\itemstack{0}{2}{col1}{1/.49,.83/.97,.95/1.51,.77/2.02,.89/2.44,.81/3}}
\def\blueMiddleMiddle{\itemstack{2}{2}{col1}{.86/.91,1/1.73,.77/2.20,.94/2.81}}
\def\blueMiddleRight{\itemstack{6}{-2}{col1}{.93/1.03,.78/1.95,1/2.92}}
\def\blueTopLeft{\itemstack{0}{2}{col1}{.80/.63,.92/1.30,.76/1.86,1/2.43,.86/3}}
\def\blueTopRight{\itemstack{6}{-2}{col1}{1/.97,.78/1.84,.91/2.76}}

\def\removepartialitem #1#2#3#4 {
    \fill[white, draw=none, opacity = .5] (#1,#2) rectangle (#3,#4); 
}

\title{Online Demand Strip Packing:\texorpdfstring{\\}{ }Absolute and Asymptotic Guarantees\thanks{Building on the preliminary version \cite{BruchholdEMRV26} presented at ESA 2026, we significantly strengthen and simplify the analysis and add results about the asymptotic competitive ratio.}}

\date{December 1, 2026}

\newcommand{\email}[1]{\texttt{#1}}

\author[1]{Sebastian Bruchhold\thanks{The first and second author were funded by the Deutsche Forschungsgemeinschaft (DFG, German Research Foundation) under Germany's Excellence Strategy -- The Berlin Mathematics Research Center MATH+ (EXC-2046/1, EXC-2046/2, project ID: 390685689) during this work.}}
\author[1]{Franziska Eberle$^{\dagger}$}
\author[2]{Georgios Moneftsis}
\author[3]{Malin Rau\thanks{The fourth and fifth author were funded by the Swedish Research Council under grant number 2025-04724 during this work.}}
\author[3]{Albert Vesterlund$^{\ddagger}$}

\affil[1]{Goethe University Frankfurt
\authorcr
\email{\string{bruchhold, f.eberle\string}@em.uni-frankfurt.de}}

\affil[2]{Technische Universität Berlin
\authorcr
\email{gmoneftsis@gmail.com}}

\affil[3]{Chalmers University of Technology \& University of Gothenburg
\authorcr
\email{\string{malin.rau, albertv\string}@chalmers.se}}

\begin{document}
\maketitle

\begin{abstract}
In the Demand Strip Packing problem (DSP), we are given a finite set of tasks, each characterized by a specific duration and energy demand. 
These tasks need to be scheduled non-preemptively within a given time frame while minimizing the peak demand: the maximum amount of energy consumed by the tasks being executed at any point in time. 
We are the first to consider the \emph{online} variant of the problem, where tasks are revealed to an algorithm one by one in a list. 
Upon arrival, each task must be assigned an irrevocable start time before the next task in the list is revealed. 
As usual in online optimization, we evaluate the performance of online algorithms using competitive analysis. 
We give a strictly~$3.667$-competitive algorithm for Online DSP, which is stronger than the respective bound of~$6.479$ for the related problem Online Strip Packing. 
Additionally, we give the first deterministic algorithm with an asymptotic competitive ratio of~$1.5 + \eps$ for Online Minimum Peak Appointment Scheduling and generalize it to Online DSP with the same guarantee. 
\end{abstract}

\section{Introduction}
    We investigate a novel online scheduling problem, Online Demand Strip Packing. 
    Even though its offline counterpart has received considerable attention over the last five years~\cite{deppert2023,eberle2025,galvez2021,jansen2024}, and special cases~\cite{escribe2025,smedira2022} as well as related problems~\cite{hurink2007,yu2016,yu2017} have been studied in the online setting as well, we are the first to consider the online variant of the problem.

    In the Demand Strip Packing problem (DSP), we are given a \emph{time frame}~$[0,T]$ for some~$T > 0$ and a set~$\jobs$ of jobs, where each job~$j$ has a fixed duration (or \emph{processing time})~$p_j$ as well as an energy demand~$e_j$ and needs to be scheduled in~$[0,T]$, i.e., for each job in~$\jobs$, we must decide on a \emph{start time}~$0\leq s_j \leq T - p_j$. 
    At any point in time~$t\in[0,T]$, we define the \emph{load} at~$t$ as the total energy demand of all jobs that are running at time~$t$, i.e., $\load(t) \coloneqq \sum_{j: s_j \leq t < s_j + p_j} e_j$, and the objective is to \emph{minimize the maximum total energy demand} or maximum load over the time frame. 
    
    In Online Demand Strip Packing, the jobs in~$\jobs$ are revealed one after the other in a list to the algorithm, which is forced to irrevocably assign a start time to a just-revealed job before observing the next job. 
    We typically overload notation and let $\jobs$ be both the set of jobs as well as the tuple of jobs in the order in which they are revealed online.

    An important application of DSP arises in the context of smart-grid scheduling: 
    The \emph{smart grid} presents a new paradigm for the production and distribution of electricity, which offers potential solutions to the challenges posed by the integration of renewable energy sources. 
    A critical novelty of the smart grid is the bidirectional flow of information between energy producers and consumers~\cite{Masters13}: 
    Smart-grid technologies allow grid operators to control not only the supply side but also the demand side and to adapt industrial (e.g., steel production) and household processes (e.g., charging an electric vehicle) according to energy production patterns, which are heavily weather dependent and, as such, highly volatile for most renewable energy sources, such as wind and solar. 
    This stands in stark contrast to fossil-fuel-driven electricity production, which can more readily meet the increasing demand due to population growth, economic activity, and technological progress, but causes significant harm to the environment.

    When modeling each industrial and household process as an individual job with duration and energy demand, DSP allows for minimizing the maximum energy demand over a given time frame, i.e., over a day or a week.
    Developing good algorithms for DSP is an important stepping stone in matching energy consumption patterns to its production patterns as eventually required by the smart grid.  

    DSP has recently been the subject of extensive research~\cite{deppert2023,eberle2025,galvez2021,jansen2024}.
    Because the problem is known to be~$\mathit{NP}$-hard, research has focused on polynomial-time and pseudo-polynomial approximation algorithms\footnote{An $\alpha$-\emph{approximation algorithm} is a polynomial-time algorithm whose maximum load is within a factor~$\alpha$ of that of an optimal schedule.}. 
    In fact, the question of approximating DSP in polynomial time is effectively settled since a recently developed polynomial-time algorithm attains an approximation ratio of~$\frac{3}{2}+\eps$~\cite{eberle2025}, while it is known that no polynomial-time algorithm can have an approximation ratio below~$\frac{3}{2}$ unless~$P=\mathit{NP}$~\cite{YawMML14}. 

    While these algorithms are major theoretical results, they are based on the key assumption that the scheduler possesses all information about the instance at hand. 
    Especially in a real-life grid, this does not have to be the case, since energy-consuming processes are inherently uncertain. 
    A smart-grid system may be required to assign start times while only being aware of a small fraction of the jobs to be scheduled. 
    As a result and due to its theoretical importance, Online Demand Strip Packing is of interest, and we are the first to investigate it.

As usual, we evaluate the performance of online algorithms using competitive analysis; that is, we determine the worst-case ratio between the maximum energy load $\alg(\joblist)$ achieved by an online algorithm~$\alg$ and the maximum energy load $\opt(\joblist)$ of an optimal offline solution over all possible instances~$\joblist$. 
More precisely, we say that an algorithm is $\rho$-\emph{competitive}
if there is a constant~$\kappa \geq 0$ such that, for all instances~$\joblist$, we have
\[
    \alg(\joblist) \leq \rho \cdot \opt(\joblist) + \kappa \, .
\]
An algorithm is \emph{strictly} $\rho$-\emph{competitive} if~$\kappa = 0$ holds in the above definition. 
The infimum~$\rho_\alg$ such that \alg is strictly $\rho_\alg$-competitive is called the \emph{competitive ratio}.
We also use the \emph{asymptotic competitive ratio} $\rho^*$ to determine the asymptotic behavior of an algorithm for instances where~$\opt(\joblist)$ is large, e.g., significantly larger than the maximum energy demand~$\max_{j\in\joblist} e_j$, and it is defined as 
\[
    \rho^* \coloneqq \inf \Big\{\rho \;\Big|\; \exists \kappa \colon \alg(\jobs) \leq \rho \cdot \opt(\jobs) + \kappa \text{ for all } \jobs \text{ with } \max_{j \in \jobs} e_j \leq 1 \Big\} \, .
\]

While related problems such as Makespan Minimization, Minimum Peak Appointment Scheduling (MPAS), and (Geometric) Strip Packing have been considered in an online setting, we are the first to investigate Online DSP, and we hope to foster future research. 
We design a strictly~$3.667$-competitive algorithm for Online DSP\footnote{This result improves upon the published $4.263$-competitive algorithm by~\cite{BruchholdEMRV26}.} and, hence, distinguish Online DSP from Online Strip Packing, for which the current best upper bound is~$6.479$.
Since Online Makespan Minimization is a special case of Online DSP, the lower bound of $1.88$ by \cite{rudin2001} also holds for the more general problem. 
Further, we derandomize the $1.5$-competitive algorithm by \cite{escribe2025} for MPAS and give the first deterministic algorithm for this other special case of Online DSP, losing an additive $\eps>0$ in the process. 
This result clearly separates Online MPAS from Online Bin Packing, for which a lower bound of~$1.542$ on the asymptotic competitive ratio is known~\cite{balogh2021}.
Our simplified analysis allows us to generalize this result to Online DSP and give an online algorithm with asymptotic competitive ratio $1.5 + \eps$.  
We describe the exact relation between these problems in detail in the next section. 

\subsection*{Further Related Problems}

In this section, we give an overview of several online optimization problems that are related to Online DSP and discuss respective results.

\paragraph*{Online Bin Packing} In the Online Bin Packing problem, items of width in~$[0,1]$ and constant height appear one by one, and any algorithm must pack them into bins of width~$1$.
The objective of any algorithm is to minimize the number of bins used. 
The (absolute) competitive ratio for Online Bin Packing is~$\frac53$ due to~\cite{balogh2019}. 
After a series of algorithms for Online Bin Packing~\cite{balogh2018,johnson1973,johnson1974,lee1985,seiden2002}, the current best algorithm (in terms of the asymptotic competitive ratio) is the~$1.579$-competitive Advanced Harmonic algorithm by~\cite{balogh2018}. 
After a long line of research~\cite{liang1980,vanvliet1992,yao1980}, the current best lower bound on the asymptotic competitive ratio is~$1.542$ by~\cite{balogh2021}.  
While Bin Packing algorithms cannot directly be applied to Online (Demand) Strip Packing, partitioning the jobs according to their energy demands enables us to use Bin Packing algorithms
\emph{for each height group} individually, similarly to a technique for Online Strip Packing, which we discuss next. 

\paragraph*{Online Strip Packing} In this problem, a sequence of rectangular jobs is given to the algorithm, which must be placed without rotation into a strip of width~$T$ and infinite height, such that the interiors of the rectangles are pairwise disjoint.
In other words, the algorithm must assign to each job \emph{both} a start time and a start height such that no two jobs overlap. The objective is to minimize the maximum height of the resulting packing. 
We refer to any feasible solution as a \emph{feasible geometric packing}. 
While any feasible geometric packing corresponds to a feasible schedule of at most the same height, i.e., maximum energy load, the reverse is not true~\cite{bladek2015,galvez2021}. 
In fact, there are instances where the two optima are a factor~$\frac54$ apart~\cite{galvez2021}. 

A class of algorithms that have been intensely studied in the context of Online Strip Packing are \emph{shelf algorithms}: They create horizontal bins (\emph{shelves}) in the strip for jobs of similar height. Two jobs belong to the same class if both their heights are in~$(r^{k+1},r^k]$ for some~$k\in\Z$; shelves for that class have a height of~$r^k$. For each class, incoming jobs are placed into a shelf associated with that class using an Online Bin Packing algorithm, creating a new shelf on top of the current packing whenever the Bin Packing algorithm opens a new bin.
To construct a shelf algorithm, it thus suffices to decide on an Online Bin Packing algorithm and a value of the parameter~$r\in(0,1)$. The current best algorithms are indeed generalizations of shelf algorithms: 
The algorithm by Yu, Mao, and Xiao~\cite{yu2017} achieves a competitive ratio of~$6.479$, while the current best lower bound of~$2.618$ by Yu, Mao, and Xiao~\cite{yu2016} still leaves a wide gap. 
The asymptotic competitive ratio is much better understood: The algorithm by Han et al.~\cite{han2007} achieves an asymptotic competitive ratio of~$1.589$, and the lower bound of~$1.542$ by Balogh et al.~\cite{balogh2021} almost matches it.

\paragraph*{Online Minimum Peak Appointment Scheduling}
The important special case of Online DSP with uniform energy demands, i.e.,
$e_j = 1$
for all~$j\in \jobs$, is known as Online Minimum Peak Appointment Scheduling (MPAS), sometimes also as Online Minimum Peak Job Scheduling (MPJS). 
We are again interested in minimizing the maximum load at any point in~$[0,T]$, which is equivalent to the number of jobs that are active at that point.
While this problem can also be solved using an Online Bin Packing algorithm, the key difference is that an algorithm for MPAS only has to assign each job a start time but \emph{not} a bin into which the job should be placed. 
Thus, a natural question is whether a schedule given by an algorithm for MPAS can be translated into a feasible Bin Packing solution with max-load many bins (in hindsight). 

Escribe, Hu, and Levi~\cite{escribe2025} answer this question in the affirmative giving a graph-theoretic proof; Moneftsis~\cite{moneftsis2025} also gives a combinatorial proof. 
Hence, the offline optimal solutions of MPAS and Bin Packing coincide, implying that \emph{upper} bounds on the competitive ratio immediately carry over. 
Therefore, there is a \mbox{strictly~$\frac{5}{3}$-competitive} algorithm for Online MPAS~\cite{balogh2019}, and $1.579$ also is an upper bound on the asymptotic competitive ratio~\cite{balogh2018}. 
We show that the higher flexibility in Online MPAS can be used to improve
beyond the asymptotic lower bound for Online Bin Packing by giving an asymptotically $(1.5 + \eps)$-competitive algorithm for any~$\eps > 0$, and thus clearly separate these two problems also in the deterministic setting; it has been know to hold for randomized algorithms~\cite{escribe2025,smedira2022}, which we do not detail here.  
Bearing in mind that lower bounds from Online Bin Packing do not necessarily hold for Online MPAS, the currently best lower bound on the competitive ratio is~$1.5$ due to Escribe, Hu, and Levi~\cite{escribe2025} and on the asymptotic competitive ratio is~$1.269$ due to~Balogh et al.~\cite{balogh2022}.

\paragraph*{Online Makespan Minimization}
The special case of Online DSP with uniform processing times, i.e., $p_j = 1$ for $j\in \jobs$ and $T \in \mathbb N$, can be shown to be equivalent to Online Makespan Minimization by identifying the processing time with the machine requirement, and the energy demand with the processing requirement; a job starting at time~$t \in \mathbb{N}_0$ is interpreted as being assigned to machine~$i = t+1$ and $m = T$ is the number of machines.  
We are interested in assigning each job~$j$ to a machine $i \in [m]$, which increases its load by the processing requirement of $j$,
such that the maximum load is minimized.
After a long line of research~\cite{Albers99,BartalFKV95,FleischerW00,GalambosW93,Graham66,KargerPT96}, starting with Graham's strictly $(2 - \frac{1}{m})$-competitive \textsc{List Scheduling} algorithm~\cite{Graham66}, the current best algorithm by Fleischer and Wahl achieves a competitive ratio of~$1.92$~\cite{FleischerW00}, while the best lower bound of~$1.88$ is due to Rudin~\cite{rudin2001}. 

\subsection*{Structure of the Paper}

The rest of the paper is structured as follows: We start by giving our $3.667$-competitive algorithm for Online DSP and show that its analysis is tight by designing a matching lower bound. We then switch to Online MPAS and design an asymptotically $(1.5 + \eps)$-competitive algorithm for every $\eps > 0$. 
This algorithm is inspired by the randomized asymptotically $1.5$-competitive algorithm by~\cite{escribe2025}. 
We complement the general upper bound again by a matching lower bound showing that our way of ``derandomizing'' the just-mentioned algorithm cannot lead to an asymptotic competitive ratio below~$1.5$. 
In the last section, we finally extend our deterministic algorithm for MPAS also to DSP and argue how to change the analysis in order to maintain the asymptotic guarantee of $1.5+\eps$. 

\section{Absolute Upper Bound}\label{sec:algorithm}\label{sec:absolute}

We present our shelf-inspired algorithm \textsc{alternating First Fit}$_r$,
denoted \aff for shelf-height parameter~$r = \frac{1}{2}$.
We complement the upper bound of~$\frac{11}{3} \approx 3.667$ on its competitive ratio achieved for shelf-height parameter~$r = \frac{1}{2}$ by a matching lower bound.

\subsection{The Algorithm \texorpdfstring{\normalfont\textsc{alternating First Fit}$_r$}{alternating First Fit}}\label{subsec:absolute-upper-bound}
Given a list~$\joblist$ and a time horizon~$T$, a job~$j\in \jobs$ is \emph{wide} if $p_j > \frac T2$, and \emph{narrow} otherwise. 
We denote the respective subsets of jobs by $\wide$ and $\narrow$. 
The \aff algorithm uses parameter $r=\frac12$ to geometrically partition jobs based on their energy demand.
Borrowing notation from Online Strip Packing, we assign each job $j$ a \emph{shelf height}~$r^k$ with $k \in \mathbb{Z}$ such that $e_j \in (r^{k+1},r^k]$
and then pack jobs into their respective shelves using the \textsc{First Fit} algorithm (\ff) with two important twists:
\begin{itemize}
    \item We schedule only \emph{narrow} jobs with \ff{} (similar to~\cite{hurink2007,yu2017} for Online Strip Packing).
    \item We use \emph{left-} and \emph{right-justified} shelves.
\end{itemize}

More concretely, upon receiving a wide job~$j$, we set its start time to~$0$ and do not assign it to any shelf. 
Conversely, a narrow job~$j$ is scheduled in a shelf of height~$r^k$ with $e_j \in (r^{k+1},r^k]$ according to standard \ff.
That is, we assign the job to the lowest, i.e., earliest created, shelf of height~$r^k$ where it still fits and, if no such shelf exists, we open a new shelf.

For~$k \in \Z$ odd, all shelves of height~$r^k$ are left-justified, i.e., a new job assigned to such a shelf either starts at~$0$ (if it is the first such job) or at the end time of the job previously assigned to the shelf if the total width of jobs in the shelf does not exceed~$T$.  
For~$k\in\Z$ even, all shelves of height~$r^k$ are right-justified, i.e., a new job either finishes at~$T$ or at the start time of the previous job. 

\subsection{The Analysis}\label{subsec:analysis}
We show the following upper bound on the competitive ratio of \aff with left- and right-justified shelves for Online Demand Strip Packing, where $\alpha(\jobs)$ denotes the total area of jobs $\jobs$.

\begin{restatable}{theorem}{upperbound}\label{thm:absolute:upper-bound:3.67}
    The algorithm \textup{\textsc{alternating First Fit}}$_r$ with parameter $r=\frac12$ achieves maximum energy demand \[
    \aff (\jobs) \leq 2 \cdot \frac{\alpha(\jobs)}{T} + \frac53 \max_{j\in\jobs} e_j  \leq \frac{11}3 \opt(\jobs) \, .
    \]
\end{restatable}

\subparagraph*{Overview of the Analysis}
The crucial ingredient that distinguishes the analysis of shelf algorithms for Online DSP from those for Online Strip Packing and allows us to go beyond the current limitations of the analysis is the following: While, in Strip Packing,
the heights of shelves cannot be adapted retrospectively, in DSP, we care about the \emph{actual load} contributed by the jobs in~$\jobs$ at any given point~$t\in[0,T]$; sometimes we are interested in the load from a subset of jobs~$\jobs'\subseteq \jobs$ and we denote this by~$\load_{\jobs'}(t)$. 
Often, we in fact employ upper bounds on~$\load_{\jobs'}(t)$ such as the total height of the shelves to which the jobs in~$\jobs'$ were assigned. (This is the \emph{only} feasible bound in Strip Packing.)
When bounding the load at a point~$t$, we distinguish the energy demand required by wide and by narrow jobs.

Intuitively, we can bound the total load contributed by wide jobs in terms of the area of the respective jobs. 
For wide jobs, the total load is at most~$\frac{2}{T}$ times their respective area (cf.\ \Cref{obs:absolute case:wide jobs}). 
For narrow jobs, we will show that we can bound their total load by~$\frac{2}{T}$ times their respective area plus~$\frac53$~times the height of a tallest narrow job, denoted by~$e_{\max}$: 
Similar to the analysis of \textsc{First Fit} for Bin Packing, we use that no earlier shelf could accommodate a job assigned to a later shelf and bound their load in terms of the area plus an extra term, reflecting the contribution of the last shelf in \Cref{lem:absolute case:chains of narrow jobs}. 
Additionally, using alternating shelves ensures that only the last shelves of \emph{every other} shelf height contribute with potentially little area, and we can bound these extra terms by a geometric-series argument in \Cref{lem:absolute case:series}. 

Let~$\alpha(\jobs')$ denote the total area of jobs in~$\jobs'$, i.e., $\alpha(\jobs') \coloneqq \sum_{j\in \jobs'} p_j \cdot e_j$. 
Since any feasible solution must schedule all jobs, the following observation is trivial. 

\begin{observation}\label{obs:opt-vs-area}
    For any set~$\jobs$ and any interval of width~$T$, we have
    \[
        \opt(\jobs) \geq \frac{\alpha(\jobs)}{T} \quad \text{and} \quad \opt(\jobs) \geq \max_{j\in\jobs} e_j \, .
    \]
\end{observation}

\subparagraph*{Wide Jobs}
Since any wide job has processing time greater than~$\frac T2$, the next observation follows immediately. 

\begin{observation}\label{obs:absolute case:wide jobs} For any~$t \in [0,T]$, we have $\load_{\wide}(t) \leq \frac{2\alpha(\wide)}{T}$.
\end{observation}

\subparagraph*{Narrow Jobs}

Throughout, we fix a shelf-height exponent~$k$.
Let $\shelf_k$ denote the set of narrow jobs assigned to shelves of height $r^k$ and let $S_{k,1},\ldots,S_{k,m_k}$ denote the subsets~$S_{k,i}$ of $\shelf_k$ assigned to shelf~$i$, where $m_k$ denotes the total number of shelves of height $r^k$. 
The oldest of these shelves has index~$i = 1$, and we index newer shelves increasingly.
We use $p(S_{k,i})$ to denote the width of shelf~$i$. 
Further, let $e_{k,\max}\in (r^{k+1},r^k]$ denote the height of a tallest narrow job in class~$k$. 

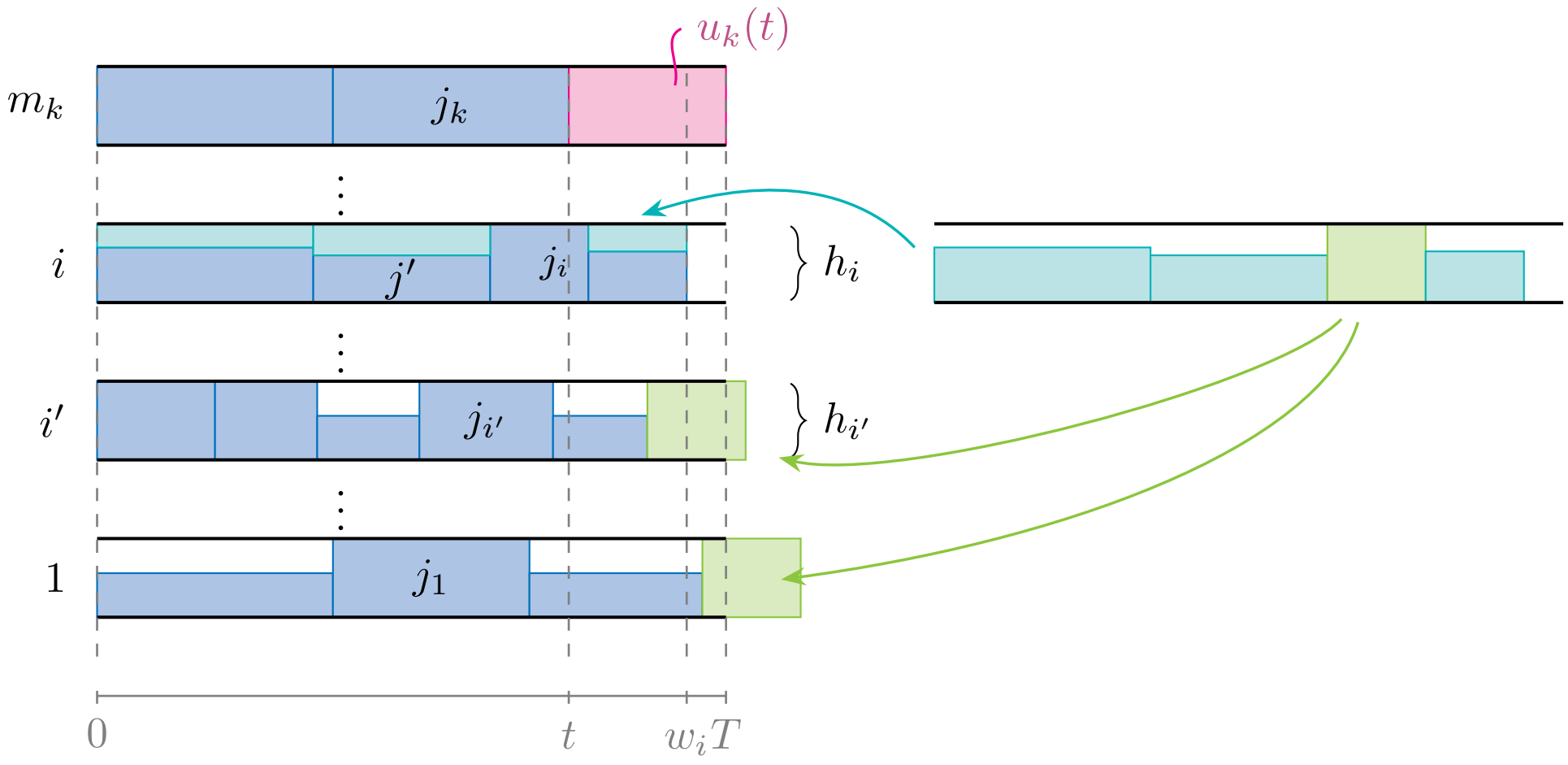
\begin{figure}
\centering
\begin{tikzpicture}[
  x=6.4mm, y=6.4mm,
  shelf/.style={black, line width=.75pt},
  time line/.style={gray, line width=.5pt},
  time guide/.style={time line, dashed},
  measure/.style={decorate, decoration={brace, amplitude=3.5pt}},
  pink note/.style={text=magenta!75!black},
  teal note/.style={text=teal!85!black},
  lime note/.style={text=green!45!black},
  transfer/.style={line width=.65pt, -{Stealth[length=2mm]}},
  job/.style={fill=col1!30, draw=col1},
  remainder/.style={fill=col2!30, draw = col2},
  reg copy/.style={fill=col3!30, draw = col3},
  imp copy/.style={fill=col4!30, draw = col4}
]
  \def\endTime{8}
  \def\markedTime{6}
  \def\usedWidth{7.5}
  \def\braceX{8.82}

  \begin{scope}[shift={(0,6)}]
    \fill[job] (0,0) rectangle (3,1);
    \fill[job] (3,0) rectangle (\markedTime,1);
    \fill[remainder] (\markedTime,0) rectangle (\endTime,1);
  \end{scope}

  \begin{scope}[shift={(0,4)}]
    \fill[job] (0,0) rectangle (2.75,.70);
    \fill[job] (2.75,0) rectangle (5,.60);
    \fill[job] (5,0) rectangle (6.25,1);
    \fill[job] (6.25,0) rectangle (\usedWidth,.65);
    \fill[reg copy] (0,.70) rectangle (2.75,1);
    \fill[reg copy] (2.75,.60) rectangle (5,1);
    \fill[reg copy] (6.25,.65) rectangle (\usedWidth,1);
  \end{scope}

  \begin{scope}[shift={(0,2)}]
    \fill[job] (0,0) rectangle (1.5,1);
    \fill[job] (1.5,0) rectangle (2.80,1);
    \fill[job] (2.8,0) rectangle (4.10,.56);
    \fill[job] (4.10,0) rectangle (5.80,1);
    \fill[job] (5.80,0) rectangle (7,.56);
    \fill[imp copy] (7,0) rectangle (8.25,1);
  \end{scope}

  \begin{scope}
    \fill[job] (0,0) rectangle (3,.56);
    \fill[job] (3,0) rectangle (5.5,1);
    \fill[job] (5.5,0) rectangle (7.7,.56);
    \fill[imp copy] (7.7,0) rectangle (8.95,1);
  \end{scope}

  \begin{scope}[shift={(10.65,4)}]
    \fill[reg copy] (0,0) rectangle (2.75,.70);
    \fill[reg copy] (2.75,0) rectangle (5,.60);
    \fill[imp copy] (5,0) rectangle (6.25,1);
    \fill[reg copy] (6.25,0) rectangle (\usedWidth,.65);
    \draw[shelf] (0,0) -- (\endTime,0);
    \draw[shelf] (0,1) -- (\endTime,1);
  \end{scope}

  \foreach \level in {0,1,2,3,4,5,6,7}
    \draw[shelf] (0,\level) -- (\endTime,\level);
  \draw[time guide] (0,-.5) -- (0,7);
  \draw[time guide] (\markedTime,-.5) -- (\markedTime,7);
  \draw[time guide] (\endTime,-.5) -- (\endTime,7);
  \draw[time guide] (\usedWidth,-.5) -- (\usedWidth,7);

  \node[left] at (-.20,6.5) {$m_k$};
  \node[left] at (-.20,4.5) {$i$};
  \node[left] at (-.20,2.5) {$i'$};
  \node[left] at (-.20,.5) {$1$};
  \foreach \level in {1.52,3.52,5.52}
    \node at (3.10,\level) {$\vdots$};

  \node at (4.50,6.50) {$j_k$};
  \node at (3.875,4.30) {$j'$};
  \node[anchor=west, inner sep=0pt, font=\small] at (5.625,4.5) {$j_i$};
  \node at (4.95,2.50) {$j_{i'}$};
  \node at (4.25,.50) {$j_1$};

  \draw[measure] (\braceX,4.97) -- (\braceX,4.03)
    node[midway, right=4pt] {$h_i$};
  \draw[measure] (\braceX,2.97) -- (\braceX,2.03)
    node[midway, right=4pt] {$h_{i'}$};

  \draw[time line] (0,-1) -- (\endTime,-1);
  \foreach \position/\labelText in {0/0,\markedTime/{t\vphantom{T}},\usedWidth/{w_i\vphantom{T}},\endTime/T} {
    \draw[time guide] (\position,-1.1) -- (\position,-0.9);
    \node[below, text=gray,anchor=north] at (\position,-1.1) {$\labelText$};
  }

  \node[pink note] (remainder) at (8.23,7.48) {$u_k(t)$};
  \draw[col2, line width=.6pt]
    (7.35,6.76) to[out=75,in=205] (remainder.west);

  \draw[transfer, col3] (10.40,4.70)
    .. controls (9.55,5.60) and (8.27,5.55) .. (6.92,5.11);

  \draw[transfer, col4] (15.83,3.79)
    .. controls (15.05,2.96) and (10.15,1.67) .. (8.67,2.03);
  \draw[transfer, col4] (16.04,3.75)
    .. controls (15.54,2.13) and (12.18,.94) .. (8.70,.48);
\end{tikzpicture}

\caption{The magenta part in shelf $m_k$ represents $u_k(t)$. 
The copies of the other jobs in shelf~$i$ (marked in teal) fill the area of shelf $i$ to $w_i \cdot h_i$. 
The copy of $j_i$ (marked in green) together with some part of ($j'$)'s copy can be used to fill the area of any lower shelf from $w_{i'} h_{i'}$ to $T h_{i'}$ as both jobs did not fit in shelf $i'$.}
\label{fig:abs:chain lemma}
\end{figure}

The following lemma bounds the load contributed by jobs in $\shelf_k$ in terms of their total area plus some error term which essentially measures the ``density'' of the last shelf of height~$r^k$ (cf.\ \Cref{fig:abs:chain lemma}). 

\begin{lemma}\label{lem:absolute case:chains of narrow jobs}
    For $r = \frac12$, $k \in \mathbb Z$, and $t \in [0,T]$, we have 
    \[
        \sum_{i=1}^{m_k} \load_{S_{k,i}}(t) \leq 2 \sum_{i=1}^{m_k} \frac{\alpha(S_{k,i})}T +  \frac{u_k(t)}T \, ,
    \]
    where
        \[
            u_k(t) \coloneqq \begin{cases}
            e_{k,\max}\big( T-p(S_{k,m_k})\big) & \text{if $\load_{S_{k,m_k}}(t) > 0$} \\
            0 & \text{otherwise.}
        \end{cases}
    \]   
\end{lemma}

\begin{proof}
    Fix $t \in [0,T]$ and $k$. 
    For simplicity, drop the index $k$ when referring to $S_{k,i}$, $m_k$, and $u_k(t)$. Let $e \coloneqq e_{k,\max}$. Let $w_i \coloneqq p(S_i)$ and $h_i \coloneqq \load_{S_i}(t)$. 
    Note that for any $j \in S_i$ we have that 
    \begin{equation}\label{eq:job width vs empty space}
        p_j > T - w_{i'}
    \end{equation}
    for $i' < i$ by definition of \aff as $j$ did not fit in shelf $S_{i'}$ on arrival and the width of a shelf does not decrease over the course of \aff. 
    
    Further, let $j_i$ denote the job in shelf $S_i$ with $s_j \leq t < s_j + p_j$, or the first job assigned to shelf~$S_i$ if $S_i$ does not overlap~$t$. 
    Then, $h_i = e_{j_i}$ if $S_i$ overlaps~$t$, and $h_i = 0$ otherwise.
    By definition, $p_{j_i} \leq \frac T2$. 

    Fix $1 \leq i \leq m$ with $|S_i| \geq 2$ and let $j' \in S_i \setminus \{j_i\}$ denote another job in $S_i$. 
    Since $\big(\frac12\big)^{k+1} < e_{j'} \leq \big(\frac12)^{k}$, we have $2 e_{j'} > \big(\frac12\big)^k \geq e$. 
    Hence,
    \[
        2 \alpha(j') = 2 p_{j'} e_{j'} \geq p_{j'} e = p_{j'} h_i + p_{j'} (e - h_i) 
    \]
    and, thus, we can split up $2 \alpha(S_i)$ into $w_i \cdot h_i$ plus some additional term as follows
    \begin{align}
        2 \alpha(S_i) & = 2 \sum_{j\in S_i} \alpha(j) \geq 
        (w_i - p_{j_i} - p_{j'}) \cdot e + p_{j_i} \cdot h_i + p_{j'} \cdot h_i + \big(p_{j_i}\cdot h_i + p_{j'} \cdot (e - h_i)\big) \notag \\
        & \geq w_i \cdot h_i + \min\{p_{j_i}, p_{j'}\} \cdot e \, . \notag
        \shortintertext{
            Using \eqref{eq:job width vs empty space} to lower bound the processing times of $j_i$ and $j'$ as well as $h_{i'} \leq e$ for every $i' \in [m]$, we obtain
        }
        2 \alpha(S_i) & \geq w_i \cdot h_i + (T - w_{i'}) \cdot h_{i'} \label{eq:lower bound on area}
    \end{align}
    for any $1 \leq i' < i$. 
    Remember that \eqref{eq:lower bound on area} is true if $|S_i|\geq 2$. 
    For each $i < m$, $|S_i| \geq 2$ holds as otherwise $w_i = p_{j_i} \leq \frac T2$ and $p_{j_m}\leq \frac T2$, contradicting \eqref{eq:job width vs empty space}. 
    Hence, for $1 \leq i < m$, we have 
    \begin{equation*}\label{eq:lower bound on A_i}
        2 \alpha(S_i) \geq w_i \cdot h_i + (T - w_{i-1}) \cdot h_{i-1} \, , \tag{$A_i$}
    \end{equation*}
    with the convention $w_0 = 0 = h_0$. 

    If $|S_m| = 1$ and $\load_{S_m}(t) > 0$, we can use the term $u_k(t) = e (T - w_m)$ similarly to $2\alpha(j')$ in the above calculation: 
    Since $|S_m| = 1$, $w_m = p_{j_m} \leq \frac T2$ and hence $(T-w_m) \geq \frac T2 \geq w_m$. 
    Further, \eqref{eq:job width vs empty space} implies implicitly that $T - w_{i'} \leq \frac T2$ for any $1\leq i' < m$. 
    Thus, 
    \begin{align}        
        2 \alpha(S_m) + u_k(t) & = 2 p_{j_m}  \cdot e_{j_m} + (T - w_m) e = 2 w_m \cdot h_m + (T- w_m) e \notag \\
        & \geq \big( w_m \cdot h_m + (T-w_m) h_m \big) + \big( w_m \cdot h_m + (T- w_m) (e- h_m) \big) \notag \\
        & \geq T \cdot h_m + w_m \cdot e  \notag \\
        & \geq T \cdot h_m + (T-w_{i'}) \cdot h_{i'} \label{eq: lower bound on area_m 1}
    \end{align}
    for each $1 \leq i' < m$, where we used $w_m = p_{j_m}$ and \eqref{eq:job width vs empty space} in the last inequality.     
    If $|S_m| = 1$ and $\load_{S_m}(t) = h_m = 0$, we have similarly 
    \begin{equation}\label{eq: lower bound on 2 area_m 2}        
        2\alpha(S_m) + u_k(t) = 2 p_{j_m} \cdot e_{j_m} + 0 \geq T \cdot 0 + p_{j_m} \cdot e \geq T \cdot h_m + (T- w_{i'}) h_{i'} \, .
    \end{equation} 
    Using \eqref{eq:lower bound on area} if $|S_m|\geq 2$ or using \eqref{eq: lower bound on area_m 1} and \eqref{eq: lower bound on 2 area_m 2} if $|S_m| =1$, we obtain in all three cases
    \begin{equation}\label{eq:lower bound on A_m}
        2 \alpha(S_m) + u_k(t) \geq T\cdot h_m + (T - w_{m-1})\cdot h_{m-1} \tag{$A_m$} \, .
    \end{equation}

    In order to show the lemma statement, we sum the inequalities~\eqref{eq:lower bound on A_i} for $1\leq i < m$ and \eqref{eq:lower bound on A_m}, and rearrange the resulting terms to obtain
    \begin{align*}
        2 \sum_{i=1}^m \alpha(S_i) + u_k(t) & \geq w_1 h_1 + \sum_{i=2}^{m-1} \Big( w_i h_i + (T - w_{i-1}) h_{i-1} \Big) + T h_m + (T-w_{m-1}) h_{m-1} \\
        & = \sum_{i=1}^m T h_i \\
        & = T \sum_{i=1}^m \load_{S_i}(t) \, ,
    \end{align*}
    as required.     
\end{proof}

Let $K \in \mathbb Z$ be the shelf-height exponent of a tallest narrow job, i.e., $\big(\frac12\big)^{K +1} < e_{\max} \leq \big(\frac12\big)^{K}$. 
Then, for all narrow jobs $j$, we have that $e_j \leq \big(\frac12\big)^K$ and accordingly $k$ with $\big(\frac12\big)^{k+1}< e_j \leq \big(\frac12\big)^{k}$ satisfies $k \geq K$. 

Hence, it remains to bound $\sum_{k=K}^{\infty} u_k(t)$. 

\begin{lemma}\label{lem:absolute case:series}
For every $t\in[0,T]$, we have
\[
    \sum_{k=K}^\infty u_k(t) \leq \frac{5}{3}e_{\max}\cdot T \, .
\]
\end{lemma}

\begin{proof}
    By definition of~$K$, we have $e_{\max} > \big(\frac12\big)^{K+1}$, or equivalently $2 e_{\max} > \big(\frac12\big)^{K}$. 
    Further, for any $k \geq K$, we can write $k = K + l$ for $l \in \mathbb N_0$ and, hence,  
    \[
        e_{k,\max} \leq \Big(\frac12\Big)^k = \Big(\frac12\Big)^{K+l} <  \Big(\frac12\Big)^{l-1} e_{\max} \, .
    \]

    For any shelf height whose shelves are left-justified and whose last shelf $S_{k,m_k}$ overlaps $t$, the width $p(S_{k,m_k})$ is at least~$t$. Hence,
    \[
        u_k(t) = e_{k,\max}\big( T - p(S_{k,m_k})\big) \leq  \Big(\frac12\Big)^{l-1} e_{\max} (T - t) \,. 
    \]
    Similarly, for any shelf height whose shelves are right-justified and whose last shelf $S_{k,m_k}$ overlaps $t$, the width $p(S_{k,m_k})$ is at least $T-t$. 
    Thus,
    \[
        u_k(t) = e_{k,\max}\big( T - p(S_{k,m_k})\big) \leq \Big(\frac12\Big)^{l-1} e_{\max} \cdot t  \,. 
    \]
    Both of these bounds also hold if the last shelf does not overlap $t$, since then $u_k(t) = 0$. 

    By definition of \aff, the shelves for odd $k$ are left-justified and the shelves for even $k$ are right-justified. 
    We distinguish two cases depending on the justification of the tallest shelves: 
    If they are left-justified, we have that 
    \begin{align*}
        \sum_{k=K}^\infty u_k(t) & = \sum_{k=K}^\infty e_{k,\max}\big( T - p(S_{k,m_k})\big) \\
        & \leq e_{\max} \Bigg( (T-t) \cdot \bigg(1 + \sum_{l'=1}^\infty  \Big(\frac12\Big)^{2l'-1}  \bigg)   + t \cdot \sum_{l'=0}^\infty \Big(\frac12\Big)^{2l'}  \Bigg) \\
        & = e_{\max} \bigg( (T-t) \cdot \Big(1 + \frac23\Big) + t \cdot \frac43 \bigg) \\
        & \leq \frac53 e_{\max} \cdot T \, . 
    \end{align*}
    If they are right-justified, we have that 
    \begin{align*}
        \sum_{k=K}^\infty u_k(t) & = \sum_{k=K}^\infty e_{k,\max}\big( T - p(S_{k,m_k})\big) \\
        & \leq e_{\max} \Bigg( (T-t) \cdot \sum_{l'=0}^\infty \Big(\frac12\Big)^{2l'} + t \cdot \bigg(1 + \sum_{l'=1}^\infty  \Big(\frac12\Big)^{2l'-1}  \bigg)    \Bigg) \\ 
        & \leq \frac53 e_{\max} \cdot T \, ,
    \end{align*}
    proving the statement in both cases. 
\end{proof}

It remains to combine all arguments and prove \Cref{thm:absolute:upper-bound:3.67}.

\begin{proof}[Proof of \Cref{thm:absolute:upper-bound:3.67}]
    Consider a fixed time $t \in [0,T]$. 
    We can split the load accrued by \aff at $t$ into load from wide and from narrow jobs. 
    Using \Cref{obs:absolute case:wide jobs,lem:absolute case:chains of narrow jobs,lem:absolute case:series} in order, we obtain 
    \begin{align*}
        \load_\jobs(t) & = \load_\wide (t) + \load_{\narrow}(t) \\
        & \leq \frac{2 \alpha(\wide)}{T} + \sum_{k=K}^\infty \bigg( \frac{2 \alpha(\shelf_k)}{T} + \frac{u_k(t)}{T} \bigg) \\
        & \leq 2 \cdot \frac{\alpha(\jobs)}{T} + \frac53 e_{\max} \, ,
    \end{align*}
    where we used that the sets $\wide$ and $\shelf_k$ for $k \geq K$ are pairwise disjoint. 
    Finally, using the lower bounds on $\opt(\jobs)$ from \Cref{obs:opt-vs-area}, we obtain 
    \[
        \aff(\jobs) = \max_{t \in[0,T]} \load_\jobs(t) \leq 2 \cdot \frac{\alpha(\jobs)}{T} + \frac53 e_{\max} \leq \frac{11}3\opt(\jobs) \, ,
    \]
    as claimed.     
\end{proof}

We note that the use of left- and right-justified shelves does not improve the competitive ratio for Strip Packing, as upon arrival of a new job its start time as well as its \emph{start height} need to be fixed. 
In particular, the creation of a shelf (independent of its justification) does increase the possible start height for all later-created shelves by its height. 
In other words, in Strip Packing we \emph{cannot} distinguish between the height and the load. 

\subsection{Lower Bound on the Competitive Ratio of \texorpdfstring{\normalfont\aff}{aFF}}

\begin{figure}
\pgfmathsetmacro{\endTime}{8}
\pgfmathsetmacro{\slimTime}{1}
\pgfmathsetmacro{\slimTimeRemaining}{\endTime-\slimTime}
\pgfmathsetmacro{\slimDemand}{2}
\pgfmathsetmacro{\thinTime}{0.58*\slimTime}
\pgfmathsetmacro{\broadTime}{\endTime-2*\thinTime}
\pgfmathsetmacro{\broadDemand}{0.5*\slimDemand}
\pgfmathsetmacro{\maxThinDemand}{7.2*\broadDemand}
\pgfmathsetmacro{\prettyGap}{0} 
\center
\begin{subfigure}{0.4\textwidth}
\center
\begin{tikzpicture}[x=6.4mm, y=6.4mm,
  time line/.style={gray, line width=.5pt},
  time guide/.style={time line, dashed},
  jobB/.style={fill=col1!30, draw=col1},
  jobS/.style={fill=col2!30, draw=col2},
  jobT/.style={fill=col3!30, draw=col3}]
  \foreach \broadJob in {0,5}{ 
    \fill[jobB,shift={(0,{\broadJob*(\broadDemand+\prettyGap)})}] (0,0) rectangle (\broadTime,\broadDemand);
  }
  \begin{scope}[shift={(0,{-2.25*(\slimDemand+\prettyGap)})}]
  \begin{scope}[shift={(-\broadDemand/2,{3.85*(\slimDemand+\prettyGap)})}]
  \node at (0.5*\endTime,.5) {$\bullet$};
  \node at (0.5*\endTime,0) {$\bullet$};
  \node at (0.5*\endTime,-.5) {$\bullet$};
  \end{scope}
  \end{scope}
  
  \begin{scope}[shift={(0,{6*(\broadDemand+\prettyGap)})}]
  \foreach \slimJob in {0,5}{ 
    \fill[jobS,shift={(\slimJob*\slimTime,0)}] (0,0) rectangle (\slimTime,\slimDemand);
  }
  \node at (3*\slimTime,\slimDemand/2) {$\bullet$};
  \node at (3*\slimTime-.5,\slimDemand/2) {$\bullet$};
  \node at (3*\slimTime+.5,\slimDemand/2) {$\bullet$};
  \end{scope}

  \fill[jobT,shift={(\broadTime,0)}] (0,0) rectangle (\thinTime,\maxThinDemand);

  \begin{scope}[shift={(\endTime-\thinTime,0)}]
  \foreach \thinJob [remember=\currentThinDemand as \lastThinDemand,
  remember=\thinStartHeight as \lastThinStartHeight,
  evaluate=\thinStartHeight using \lastThinStartHeight+\lastThinDemand] in {0,...,6} {
    \pgfmathsetmacro{\currentThinDemand}{0.5*\maxThinDemand*0.25^\thinJob}
    \fill[jobT,shift={(0,\thinStartHeight+\thinJob*\prettyGap)}] (0,0) rectangle (\thinTime,\currentThinDemand);
  }
  \end{scope}

  \begin{scope}[shift={(0,0.5)}]
  \draw[time line] (0,-1) -- (\endTime,-1);
  \foreach \position/\labelText in {0/0,\broadTime/T - 2 \delta\hphantom{0},\endTime/T} {
    \draw[time guide] (\position,-1.1) -- (\position,-0.9);
    \node[below,text=gray,anchor=north] at (\position,-1.1) {$\labelText$};
  }
  \end{scope}
\end{tikzpicture}
\caption{An optimal schedule of broad (in blue), slim (in magenta), and thin (in teal) jobs, attaining peak demand at most $1 + r^k$.}
\end{subfigure}
\begin{subfigure}{0.4\textwidth}
\center
\begin{tikzpicture}[x=6.4mm, y=6.4mm,
  time line/.style={gray, line width=.5pt},
  time guide/.style={time line, dashed},
  jobB/.style={fill=col1!30, draw=col1},
  jobS/.style={fill=col2!30, draw=col2},
  jobT/.style={fill=col3!30, draw=col3}]
  \foreach \slimJob in {0}{ 
    \fill[jobS,shift={(0,{\slimJob*(\slimDemand+\prettyGap)})}] (0,0) rectangle (\slimTime,\slimDemand);
  }

  \begin{scope}[shift={(\slimTime,0)}]
  \foreach \broadJob in {0}{ 
    \fill[jobB,shift={(0,{\broadJob*(\slimDemand+\prettyGap)})}] (0,0) rectangle (\broadTime,\broadDemand);
  }
  \end{scope}

  \begin{scope}[shift={(0,{-2.25*(\slimDemand+\prettyGap)})}]
  \begin{scope}[shift={(0,{4.5*(\slimDemand+\prettyGap)})}]
  \node at (0.5*\endTime,.5) {$\bullet$};
  \node at (0.5*\endTime,0) {$\bullet$};
  \node at (0.5*\endTime,-.5) {$\bullet$};
  \end{scope}

  \fill[jobS,shift={(0,{6*(\slimDemand+\prettyGap)})}] (0,0) rectangle (\slimTime,\slimDemand);

  \fill[jobB,shift={(\slimTime,{6*(\slimDemand+\prettyGap)})}] (0,0) rectangle (\broadTime,\broadDemand);

  \fill[jobT,shift={(0,{7*(\slimDemand+\prettyGap)})}] (0,0) rectangle (\thinTime,\maxThinDemand);

  \begin{scope}[shift={(0,7*\slimDemand+7*\prettyGap+\maxThinDemand)}]
  \foreach \thinJob [remember=\currentThinDemand as \lastThinDemand,
  remember=\thinStartHeight as \lastThinStartHeight,
  evaluate=\thinStartHeight using \lastThinStartHeight+\lastThinDemand] in {0,...,6} {
    \pgfmathsetmacro{\currentThinDemand}{0.5*\maxThinDemand*0.25^\thinJob}
    \fill[jobT,shift={(0,\thinStartHeight+\thinJob*\prettyGap)}] (0,0) rectangle (\thinTime,\currentThinDemand);
  }
  \end{scope}
  \end{scope}

  \begin{scope}[shift={(0,0.5)}]
  \draw[time line] (0,-1) -- (\endTime,-1);
  \foreach \position/\labelText in {0/0,\slimTime/\eps\vphantom{0},\slimTimeRemaining/T - \eps\hphantom{0},\endTime/T} {
    \draw[time guide] (\position,-1.1) -- (\position,-0.9);
    \node[below,text=gray,anchor=north] at (\position,-1.1) {$\labelText$};
  }
  \end{scope}
\end{tikzpicture}
\caption{The schedule produced by \aff when given the same instance.
Note that the ellipsis hides as many slim as broad jobs.}
\end{subfigure}
\caption{Simplified example of an optimal schedule and the schedule produced by \aff side by side.}\label{fig:lb-aff}
\end{figure}

We complement our strictly $\frac{11}{3}$-competitive algorithm by a lower bound showing that our analysis is tight.

\begin{lemma}\label{lem:lb-aff}
The competitive ratio of \aff is at least $\frac{11}{3}$.
\end{lemma}

\begin{proof}
We set $r \coloneqq \frac{1}{2}$.
Let $k$ be a sufficiently large odd integer and let $\eps \in (0, r^k)$ be sufficiently small.
Let $\delta \in (\frac{\eps}{2}, \eps)$.
Moreover, let $n$ be the largest integer such that $n \cdot (r^{k + 1} + \eps) \leq 1$; that is, $n \coloneqq \lfloor 1 / (r^{k + 1} + \eps) \rfloor$.
We assume that $T$ is large enough such that $n \cdot \eps \leq T - 2 \delta$ (for example, choose $T \coloneqq 3$).

We construct an instance using $2 n + \frac{k + 1}{2}$ jobs:
First, there are $n$ \emph{broad} jobs with processing time $T - 2 \delta$ and energy demand $r^{k + 1} + \eps$ each.
Second, there are $n$ \emph{slim} jobs with processing time~$\eps$ and energy demand~$r^k$ each.
Third, there are $\frac{k + 1}{2}$ \emph{thin} jobs with processing time~$\delta$ each, having energy demands~$1 + \delta$, $r^1$, $r^3$, $r^5$, and so on up to $r^{k - 2}$, respectively; that is, after the first thin job, each job~$j \in \big[\frac{k - 1}{2}\big]$ in the sequence has energy demand~$r^{2 j - 1}$.
For ease of notation, set $k' \coloneqq \big\lfloor \frac{k}{2} \big\rfloor = \frac{k - 1}{2}$.

We show that the offline optimum attains peak demand at most~$1 + r^k$.
A corresponding schedule looks as follows (see also \cref{fig:lb-aff}):
Start all broad jobs simultaneously at time~$0$.
Start the slim jobs consecutively one after the other so that the first one starts at time~$0$, the second one at time~$\eps$, the third one at time~$2 \eps$, and so on.
The last slim job then ends at time~$n \cdot \eps \leq T - 2 \delta$.
This means that, so far, there is no energy demand in the time interval $[T - 2 \delta, T]$.
Start the thin job with energy demand~$1 + \delta$ at time $T - 2 \delta$ and start all other thin jobs simultaneously at time~$T - \delta$.
The energy demand at any point in time in $[0, T - 2 \delta)$ is $n \cdot (r^{k + 1} + \eps) + r^k \leq 1 + r^k$.
The energy demand in $[T - 2 \delta, T - \delta)$ is $1 + \delta \leq 1 + r^k$.
Finally, the energy demand in $[T - \delta, T]$ is bounded by $\sum_{j = 1}^{k'} r^{2 j - 1} = \sum_{j = 0}^{k' - 1} r^{2 j + 1} = r \cdot \sum_{j = 0}^{k' - 1} r^{2 j} \leq \frac{r}{1 - r^2} = \frac{2}{3} \leq 1 + r^k$.

We consider the schedule produced by \aff when the jobs arrive in the following order:
First, the slim and broad jobs arrive alternatingly, starting with a slim job.
Then, all thin jobs arrive in the order of decreasing energy demand.
Note that every slim and every thin job is scheduled by \aff to start at time~$0$.
Hence, the load at time~$0$ is $n r^k + (1 + \delta) + r \cdot \sum_{j = 0}^{k' - 1} r^{2 j}$.

Thus, compared to the offline optimum, we obtain
\begin{align*}
\lim_{k \to \infty} \lim_{\eps \to 0} \frac{n r^k + (1 + \delta) + r \cdot \sum_{j = 0}^{k' - 1} r^{2 j}}{1 + r^k}
&\geq \lim_{k \to \infty} \frac{(1 / r^{k + 1} - 1) r^k + 1 + r \cdot \sum_{j = 0}^{k' - 1} r^{2 j}}{1 + r^k} \\
&= \lim_{k \to \infty} \frac{1 / r - r^k + 1 + r \cdot \sum_{j = 0}^{k' - 1} r^{2 j}}{1 + r^k} \\
&= \frac{1}{r} + 1 + \lim_{k \to \infty}\frac{r}{1+r^k} \cdot \sum_{j = 0}^{k' - 1} r^{2 j} \\
&= \frac{1}{r} + 1 + r \cdot \sum_{j = 0}^\infty r^{2 j} \\
&= \frac{1}{r} + 1 + \frac{r}{1 - r^2} \, ,
\end{align*}
which equals $\frac{11}{3}$ for $r = \frac{1}{2}$, as a lower bound on the competitive ratio of \aff.
\end{proof}

\section{Asymptotic Competitive Analysis: Online MPAS}\label{sec:mpas}

In this section, we design and analyze our algorithm for Online MPAS, the special case of Online DSP where all energy demands are equal. 

\subsection{The Algorithm {\normalfont\cs} and Its Packing Subroutines}
Our deterministic asymptotically $\big(\frac32 + \eps\big)$-competitive algorithm \cs for Online Minimum Peak Appointment Scheduling, where $\eps > 0$, is inspired by the randomized asymptotically $\frac32$-competitive algorithm by~\cite{escribe2025}. 
Their algorithm relies on randomization to schedule jobs with processing times in $\big(\frac13 T,\frac23 T\big]$, i.e., medium and large jobs, while we give a deterministic way to do so, at the cost of an additional $\eps$ in the performance guarantee. 

As~\cite{escribe2025}, when scheduling incoming jobs, we use different subroutines depending on the processing time of each job.
On a high level, we distinguish between five classes of jobs: $j\in \jobs$ with $p_j > \frac23 T$ are called \emph{huge}, and jobs with $p_j \in \big(\frac12T, \frac23T\big]$ are \emph{large}. 
Jobs with $p_j \in \big(\frac13T, \frac12T\big]$ are \emph{medium}, jobs in $\big(\frac1{12}T, \frac13T\big]$ are \emph{small}, and the remaining jobs with $p_j \leq \frac1{12}T$ are \emph{tiny}. 

For each class, its subroutine can easily be described by defining a \emph{complete set of slots} into which the jobs are supposed to be scheduled, where a slot is defined either by a start time or by an end time.
\cs schedules jobs so as to fill a currently incomplete set of slots before opening the next set of slots.
We refine some of the above classes into finer subclasses, sometimes defined using~$\eps > 0$.
Without loss of generality, we assume that $\frac1\eps$ is an integer divisible by~$6$ by decreasing $\eps$ if necessary.
We give the details of these subclasses below.

\paragraph{Huge Jobs}
Recall that every huge job has processing time greater than~$\frac{2}{3} T$.
Each huge job forms its own complete set with a single slot, which we define to start at time~$0$.

\paragraph{Large Jobs}
Every large job has a processing time in $\big(\frac{1}{2} T, \frac{2}{3} T\big]$.
We make a more fine-grained distinction within this interval:
We determine, for each large job~$j$, the unique positive integer~$k$ such that $p_j \in \big(\big(\frac{1}{2} + (k - 1) \eps\big) T, \big(\frac{1}{2} + k \eps\big) T\big]$.
This defines a subclass of large jobs for each value of~$k$.
Within such a subclass, a complete set has two slots.
One slot starts at time~$0$, and the other slot ends at time~$T$.
Note that filling these slots intuitively amounts to ``balancing'' the large jobs of a subclass left and right.

\paragraph{Medium Jobs}
The medium jobs, having a processing time in $\big(\frac{1}{3} T, \frac{1}{2} T\big]$, are scheduled similarly to the large jobs.
In particular, we also consider subclasses of the form $\big(\big(\frac{1}{3} + (k - 1) \eps\big) T, \big(\frac{1}{3} + k \eps\big) T\big]$, where $k$ is a positive integer.
Within the subclass belonging to a particular value of~$k$, a complete set of jobs is, again, defined to consist of one slot starting at time~$0$ and one slot ending at time~$T$.
Informally speaking, the algorithm thus packs the medium jobs of a subclass into one left-justified ``tower'' and another right-justified one that differ in height by at most one job.

\paragraph{Small Jobs}
We also define subclasses of small jobs. 
Note that these subclasses do not depend on~$\eps$.

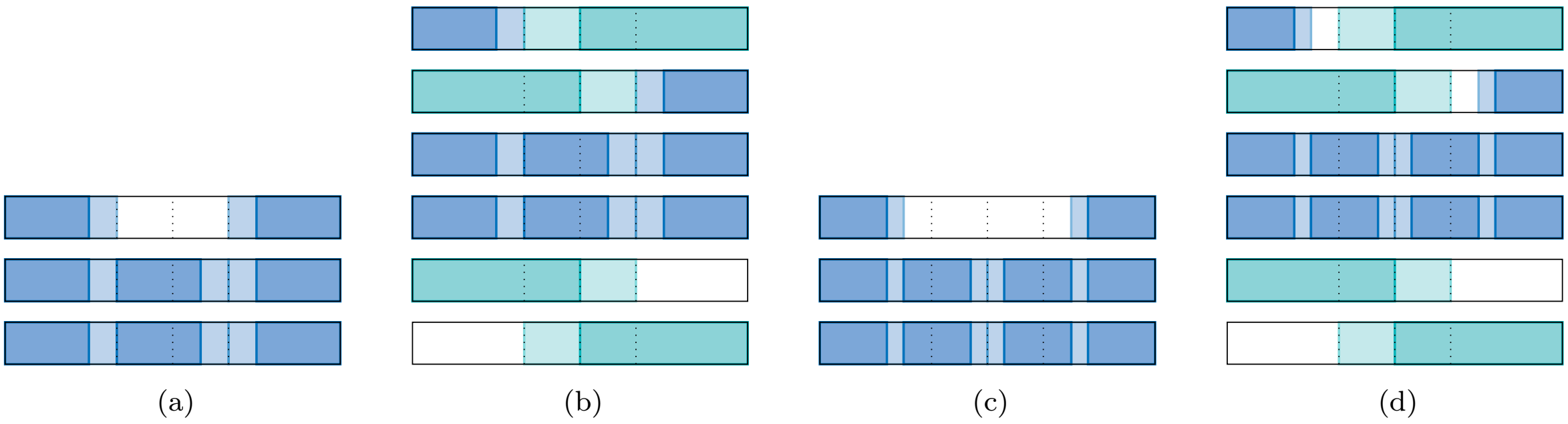
\begin{figure}[htbp]
    \centering

    \begin{subfigure}[t]{0.24\textwidth}
        \centering
         \resizebox{0.9\linewidth}{!}{%
            \begin{tikzpicture}
                \completeSetSmallItemsWithoutLarge{3}{1}{2}
            \end{tikzpicture}
        }
        \caption{}
    \end{subfigure}
    \hfill
    \begin{subfigure}[t]{0.24\textwidth}
        \centering
        \resizebox{0.9\linewidth}{!}{%
        \begin{tikzpicture}
            \smallItemSetFullBins{3}{1}{2}{2}
        \end{tikzpicture}
        }
        \caption{}
    \end{subfigure}
    \hfill
    \begin{subfigure}[t]{0.24\textwidth}
        \centering
        \resizebox{0.9\linewidth}{!}{%
        \begin{tikzpicture}
            \completeSetSmallItemsWithoutLarge{4}{1}{2}
        \end{tikzpicture}
        }
        \caption{}
    \end{subfigure}
    \hfill
    \begin{subfigure}[t]{0.24\textwidth}
        \centering
        \resizebox{0.9\linewidth}{!}{%
        \begin{tikzpicture}
            \smallItemSetFullBins{4}{1}{2}{2}
        \end{tikzpicture}
        }
        \caption{}
    \end{subfigure}

    \caption{(a) shows the complete set of slots for $\big(\frac{1}{4} T, \frac{1}{3} T\big]$, (b) shows how they are combined with large jobs, (c) shows the complete set of slots for $\big(\frac{1}{5} T, \frac{1}{4} T\big]$, and (d) shows how they are combined with large jobs.}
    \label{fig:packing-comparison:k34}
\end{figure}

\subparagraph{Processing Times in $\big(\frac{1}{k + 1} T, \frac{1}{k} T\big]$ for $k \in \{3, 4, 5\}$}

For such a subclass, we define a complete set in terms of three rows (see \cref{fig:packing-comparison:k34}).
The first and the second row have $k$ slots each.
Within either row, any slot $i \in \big\{1, \dots, \big\lceil \frac{k}{2} \big\rceil\big\}$ is defined by the start time~$\frac{i - 1}{k} T$, whereas any slot $i' \in \big\{\big\lceil \frac{k}{2} \big\rceil + 1, \dots, k\big\}$ is defined by the end time~$\frac{i'}{k} T$.
The third row has two slots:
One slot starts at~$0$, and the other slot ends at~$T$.

\begin{figure}[htbp]
    \centering

    \begin{subfigure}[t]{0.24\textwidth}
        \centering
         \resizebox{0.9\linewidth}{!}{%
            \begin{tikzpicture}
                \completeSetSmallItemsWithoutLarge{6}{1}{1}
            \end{tikzpicture}
        }
        \caption{}
    \end{subfigure}
    \hfill
    \begin{subfigure}[t]{0.24\textwidth}
        \centering
        \resizebox{0.9\linewidth}{!}{%
        \begin{tikzpicture}
            \smallItemSetFullBins{6}{1}{1}{1}
        \end{tikzpicture}
        }
        \caption{}
    \end{subfigure}
    \hfill
    \begin{subfigure}[t]{0.24\textwidth}
        \centering
        \resizebox{0.9\linewidth}{!}{%
        \begin{tikzpicture}
            \completeSetSmallItemsWithoutLarge{7}{1}{1}
        \end{tikzpicture}
        }
        \caption{}
    \end{subfigure}
    \hfill
    \begin{subfigure}[t]{0.24\textwidth}
        \centering
        \resizebox{0.9\linewidth}{!}{%
        \begin{tikzpicture}
            \smallItemSetFullBins{7}{1}{1}{1}
        \end{tikzpicture}
        }
        \caption{}
    \end{subfigure}

    \caption{(a) shows the complete set of slots for $\big(\frac{1}{7} T, \frac{1}{6} T\big]$, (b) shows how they are combined with large jobs, (c) shows the complete set of slots for $\big(\frac{1}{8} T, \frac{1}{7} T\big]$, and (d) shows how they are combined with large jobs.}
    \label{fig:packing-comparison:k67}
\end{figure}
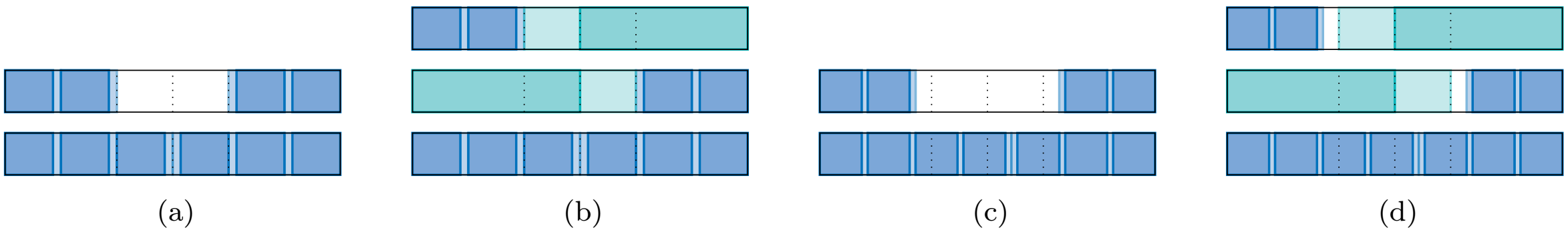

\subparagraph{Processing Times in $\big(\frac{1}{k + 1} T, \frac{1}{k} T\big]$ for $k \geq 6$}

Notably, for such a subclass, a complete set of slots now consists of two rows (see \cref{fig:packing-comparison:k67}).
The first row has $k$ slots, where each slot $i \in \big\{1, \dots, \big\lceil \frac{k}{2} \big\rceil\big\}$ starts at time~$\frac{i - 1}{k} T$, while each slot $i' \in \big\{\big\lceil \frac{k}{2} \big\rceil + 1, \dots, k\big\}$ ends at time~$\frac{i'}{k} T$.
Let $q$ be the greatest integer such that $q \cdot \frac{1}{k} \leq \frac{1}{3}$; that is, $q = \big\lfloor \frac{k}{3} \big\rfloor$.
The second row has $2 q$ slots:
Each slot~$i \in \{1, \dots, q\}$ starts at time~$\frac{i - 1}{k} T$, whereas each slot $i' \in \{q + 1, \dots, 2 q\}$ ends at time~$\frac{k + i' - 2 q}{k} T$.

\paragraph{Tiny Jobs}

A complete set of tiny jobs has two rows.
We pack tiny jobs into the first row from left to right until a tiny job arrives that cannot be packed into the row because the total processing time would exceed~$T$.
Once this occurs, we consider the first row finished and use this job to start the second row.
We pack tiny jobs into the second row from the left and from the right while ensuring that no job reaches into the middle third of the row, that is, the time interval $\big[\frac{1}{3} T, \frac{2}{3} T\big)$.
Once a tiny job arrives that cannot be packed into the second row without violating this constraint, we consider the second row finished and start a new first row with this job.

\subsection{Analysis of {\normalfont\cs}}

We now prove our upper bound on the asymptotic competitive ratio of \cs (\cref{thm:cs-32eps}).

\subsubsection{Overview of the Analysis}

The goal of the just-described complete sets of slots is to (approximately) guarantee two invariants throughout the execution of the algorithm that will be helpful in the analysis: 
Let $\completesets$ be an arbitrary \emph{complete set of jobs}, that is, a set of jobs being scheduled in a complete set of slots, and let $\height(X)$ be the packing height achieved by our algorithm when packing the job set~$X$. 
The two invariants are the following.
\begin{enumerate}[label=(I\arabic*)]
    \item The area $\alpha(\completesets)$ of jobs can be compared to its packing height: $\alpha(\completesets) \geq \frac 23 \height(\completesets)\cdot T$.  
    \item Depending on the subclass to which $\completesets$ belongs, we can assign $\ell$ complete sets of large jobs $K_L$ to $\completesets$, for some $\ell \in \mathbb{N}$, such that 
    \begin{itemize}
        \item $\alpha(\completesets \cup K_L) \geq \frac 23 \height(\completesets \cup K_L) \cdot T$ and
        \item $\height(\completesets \cup K_L) \leq \frac 32 \height(K_L)$.
    \end{itemize}
\end{enumerate}

During the analysis, we will pair complete sets of large jobs with complete sets of non-large jobs according to the rule given by the second invariant until we run out of either set. For $\cL \subseteq \jobs$ and $\cH \subseteq \jobs$ denoting the subsets of large and huge jobs, respectively, the two lower bounds 
\[
    \opt(\jobs) \geq \frac{\alpha(\jobs)}{T} \quad \textup{and} \quad \opt(\jobs) \geq \height(\cL \cup \cH) = \height(\wide)
\]
on the optimal packing height will then ensure our overall bound on the competitive ratio. 

\subsubsection{Properties of Subpackings}

First, we show that each complete set of non-large jobs satisfies invariant (I1). 

\begin{lemma}\label{lem:asymptotic-area}
Consider a complete set~$\completesets$ of non-large jobs. Then, 
\[ 
    \alpha(\completesets) \geq \frac{2}{3} H(\completesets) \cdot T \, .
\]
\end{lemma}

\begin{proof}
For simplicity, let $H = H(\completesets)$. 
We prove the statement for each (sub)class individually.
\begin{description}[font=\normalfont]
\item[Huge Jobs.]
In this case, a complete set consists of a single job~$j$, and this job~$j$ has processing time greater than $\frac{2}{3} T$.
The packing height is exactly the energy demand of~$j$, so $H = 1$.
Thus, the area of the packing is $p_j > \frac{2}{3} H T$.

\item[Medium Jobs.]
Here, a complete set consists of two jobs~$j$ and~$j'$, where $j$ has start time~$0$ and $j'$ has end time~$T$.
Since both jobs have processing time at most~$\frac{1}{2}$, they fit next to each other and we obtain packing height $H = 1$.
Given that $j$ and $j'$ each have a processing time greater than~$\frac{1}{3} T$, the area of the packing is $p_j + p_{j'} > \frac{2}{3} H T$.

\item[Small Jobs of Subclass {$\big(\frac{1}{k + 1} T, \frac{1}{k} T\big]$} for $k \in \{3, 4, 5\}$.]
A complete set has $H=3$ rows with $2k+2$ slots in total; the first two rows each contain $k$ slots, and the third row contains two slots.
The jobs in the slots have processing times greater than $\frac{1}{k + 1} T$, and thus the area of the packing is greater than $(2k+2) \cdot \frac{1}{k + 1} T = 2T = \frac23HT$.

\item[Small Jobs of Subclass {$\big(\frac{1}{k + 1} T, \frac{1}{k} T\big]$} for $k \geq 6$.]
A complete set has $H = 2$ rows and $k + 2 q = k + 2 \big\lfloor \frac{k}{3} \big\rfloor$ slots in total.
The area of the packing is greater than $\frac{1}{k + 1} T \big(k + 2 \big\lfloor \frac{k}{3} \big\rfloor\big)$, and we want to show that this is at least~$\frac{2}{3} H T = \frac{4}{3} T$.
Equivalently, we want to show that $\frac{1}{k + 1} \big(k + 2 \big\lfloor \frac{k}{3} \big\rfloor\big) \geq \frac{4}{3}$.
The inequality is easy to verify for $k \in \{6, 7\}$.
For $k \geq 8$, simple calculations show that $\frac{1}{k + 1} \big(k + 2 \big\lfloor \frac{k}{3} \big\rfloor\big) \geq \frac{1}{k + 1} \big(k + 2 \frac{k}{3} - \frac{4}{3}\big) \geq \frac{4}{3}$.

\item[Tiny Jobs.]
Consider the first row of a complete set.
Since there was a tiny job that did not fit into this row, the total processing time of jobs in the row exceeds $T - \frac{1}{12} T$.
Consider the second row now.
There was a tiny job that could not be packed there without reaching into the middle third.
Consequently, the total processing time of the second row exceeds $2 \big(\frac{1}{3} T - \frac{1}{12} T\big)$.
This packing of height $H = 2$ then has area greater than $T - \frac{1}{12} T + 2 \big(\frac{1}{3} T - \frac{1}{12} T\big) = \frac{17}{12} T > \frac{2}{3} H T$.
\qedhere
\end{description}
\end{proof}

Next, we argue that, indeed, for each complete set of non-large jobs, we can assign complete sets of large jobs so as to satisfy invariant (I2).
We start with noting that huge jobs on their own satisfy (I2) due to their width.
Recall that they satisfy (I1) by \cref{lem:asymptotic-area}.

\begin{observation}\label{obs:asymptotic-huge}
    For a complete set of huge jobs, we have \[
        \alpha(\completesets) \geq \frac23 H(\completesets) \cdot T \, .
    \]    
\end{observation}

For the remaining complete sets of tiny, small, or medium jobs, we only assign complete sets of large jobs as the following two lemmas show. 

\begin{lemma}
\label{lem:asympotic-small-and-tiny}
Let~$\completesets$ be a complete set of small or tiny jobs.
Then, there is a number $\ell \in \mathbb N$ such that if $\ell$ complete sets $\completelarge$ of large jobs exist, they can be assigned to $\completesets$ such that their combined packing satisfies
\[
    \alpha(\completesets \cup \completelarge) \geq \frac23 H(\completesets \cup \completelarge) \cdot T \quad \text{and}\quad H(\completesets\cup\completelarge) \leq \frac32 H(\completelarge) \, .
\]
\end{lemma}

\begin{proof}
We note that, in $\ell$ complete sets of large jobs, there are $\ell$ left- and $\ell$ right-justified large jobs. Denote these subsets by $L_1$ and $L_2$, respectively. 
We now prove the lemma for each (sub)class individually.
\begin{description}[font=\normalfont]
\item[Small Jobs of Subclass {$\big(\frac{1}{k + 1} T, \frac{1}{k} T\big]$} for $k \in \{3, 4, 5\}$.]
Recall that a complete set consists of three rows, where the first and second row contain $k$ jobs each and the third row contains two jobs located at the two endpoints. 
Choose $\ell \coloneqq 2$. 
We show that $\completelarge$ can be added to the complete set~$\completesets$ so as to obtain the desired properties.

Consider the first and the second row of~$\completesets$.
We additionally assign one job from~$L_1$ and one job from~$L_2$.
Together, the two rows and the two large jobs are packed into height~$4$.
Now consider the third row of~$\completesets$.
Recall that it has two slots, one starting at time~$0$ and one ending at time~$T$.
We pack the remaining job from $L_2$ next to the time-$0$ slot, and we pack the remaining job from $L_1$ next to the time-$T$ slot, which results in total height~$2$.
So, overall, $\completesets\cup\completelarge$ is packed into height~$6$.

First, note that $H(\completelarge) = 2\ell = 4$.
Hence, $H(\completesets\cup\completelarge) = 6 = \frac{3}{2} H(\completelarge)$.
Second, we have $\alpha(\completesets\cup\completelarge) > (2k+2) \cdot \frac{1}{k+1} T + 2\ell \cdot \frac{1}{2} T = 4 T = \frac{2}{3} H(\completesets\cup\completelarge) \cdot T$, where we used that $\completesets$ has $2k+2$ jobs.

\item[Small Jobs of Subclass {$\big(\frac{1}{k + 1} T, \frac{1}{k} T\big]$} for $k \geq 6$.]
Recall that a complete set now has two rows.
The first row has $k$ jobs, whereas the second row has $2 \big\lfloor \frac{k}{3} \big\rfloor$ jobs.
Here, we choose $\ell \coloneqq 1$.
Consider the second row of~$\completesets$.
It has two sequences of consecutive slots, one sequence starting at time~$0$ and one sequence ending at time~$T$.
Each sequence has $\big\lfloor \frac{k}{3} \big\rfloor$ slots.
To pack $\completesets \cup \completelarge$, we add one right-justified large job next to the time-$0$ sequence, and we add one left-justified large job next to the time-$T$ sequence.
This is feasible because the middle third of the second row of~$\completesets$ is empty (as $\big\lfloor \frac{k}{3} \big\rfloor \cdot \frac{1}{k} T \leq \frac{1}{3} T$).
Together with the first row of~$\completesets$, this gives a packing of~$\completesets \cup \completelarge$ that fits into height~$3$.

This packing of~$\completesets \cup \completelarge$ has the desired properties:
First, $H(\completesets \cup \completelarge) = 3 = \frac{3}{2} H(\completelarge)$.
Second, we have $\alpha(\completesets \cup \completelarge) > \big(k + 2 \big\lfloor \frac{k}{3} \big\rfloor\big) \cdot \frac{1}{k + 1} T + 2 \ell \cdot \frac{1}{2} T = \big(k + 2 \big\lfloor \frac{k}{3} \big\rfloor\big) \cdot \frac{1}{k + 1} T + T$.
We want to show that this is at least $\frac{2}{3} H(\completesets \cup \completelarge) \cdot T = 2 T$.
Equivalently, $\big(k + 2 \big\lfloor \frac{k}{3} \big\rfloor\big) \cdot \frac{1}{k + 1} + 1 \geq 2$ which holds because of $k + 2 \big\lfloor \frac{k}{3} \big\rfloor \geq k + 1$.

\item[Tiny Jobs.]
Recall that a complete set here also has two rows, where the middle third of the second row is unoccupied.
We again choose $\ell \coloneqq 1$.
We obtain the packing of~$\completesets \cup \completelarge$ analogously to the previous case.
Crucially, the middle third of the second row of~$\completesets$ is again empty, so $\completesets \cup \completelarge$ has height~$3$.
It is then immediate that $H(\completesets \cup \completelarge) = 3 = \frac{3}{2} H(\completelarge)$, and so it remains to analyze the area of~$\completesets \cup \completelarge$.
We have $\alpha(\completesets \cup \completelarge) > \alpha(\completesets) + 2 \cdot \frac{1}{2} T$.
Since $\alpha(\completesets) > \frac{17}{12} T$ (see the proof of \cref{lem:asymptotic-area}), this gives $\alpha(\completesets \cup \completelarge) > \frac{17}{12} T + 2 \cdot \frac{1}{2} T > 2 T = \frac{2}{3} H(\completesets \cup \completelarge) \cdot T$, concluding the proof.
\qedhere
\end{description}
\end{proof}

We show next that large jobs can be assigned to medium jobs so as to satisfy invariant (I2) while \emph{almost} satisfying invariant (I1);
there may be a shortfall in area that depends on~$\eps$.
This shortfall, in fact, is what causes our bound on the asymptotic competitive ratio to depend on~$\eps$.

\begin{lemma}\label{lem:asymptotic-medium}
Let $\completesets$ be a complete set of medium jobs. 
Then, for each complete set $\completelarge$ of large jobs, we have 
\[
    \alpha(\completesets\cup\completelarge) \geq \Big(1 - \frac{\eps}{2}\Big) \frac23 \cdot H(\completesets\cup\completelarge) \cdot T \quad \text{and} \quad 
    H(\completesets\cup\completelarge) \leq \frac32 H(\completelarge) \, . 
\] 
\end{lemma}

\begin{proof}
    We show that $H(\completesets\cup\completelarge) \leq \frac32 H(\completelarge)$ first.
    Since a complete set of large jobs contains two jobs, each with a processing time exceeding $\frac12 T$, these jobs must overlap at some point, and so $H(\completelarge) = 2$.
    A complete set of medium jobs contains two jobs, each with a processing time in $\big(\frac13 T, \frac12 T\big]$, and so these jobs fit next to each other, giving $H(\completesets) = 1$.
    The packing height of the two complete sets combined together is at most the sum of their individual packing heights.
    Thus,
    \[
        H(\completesets\cup\completelarge) \leq H(\completesets) + H(\completelarge) = 3 = \frac32 H(\completelarge) \, .
    \]

    Now, we prove that $\alpha(\completesets\cup\completelarge) \geq \big(1 - \frac12 \eps\big) \frac23 \cdot H(\completesets\cup\completelarge)$.
    Recall that the class of large jobs and the class of medium jobs are further subdivided into subclasses.
    Let $k_L$ and $k_M$ be the positive integers corresponding to the subclasses to which $\completelarge$ and $\completesets$ belong, respectively; that is
    \[
        p_j \in \bigg(\Big(\frac{1}{2} + (k_L - 1) \eps\Big) T, \Big(\frac{1}{2} + k_L \eps\Big) T\bigg] \quad \text{and} \quad p_{j'} \in \bigg(\Big(\frac{1}{3} + (k_M - 1) \eps\Big) T, \Big(\frac{1}{3} + k_M \eps\Big) T\bigg]
    \]
    for all $j \in \completelarge$ and $j' \in \completesets$.
    We distinguish two cases based on the compatibility of these processing times.

    First, suppose that the the job of $\completelarge$ starting at time~$0$ fits next to the job of $\completesets$ ending at time~$T$ and that the the job of $\completesets$ starting at time~$0$ fits next to the job of $\completelarge$ ending at time~$T$.
    In this case, we have $H(\completesets\cup\completelarge) = 2$, and thus
    \[
    \alpha(\completesets\cup\completelarge) > 2 \cdot \Big(\frac12 + \frac13\Big) T > 2 \cdot \frac23 T = \frac23 H(\completesets\cup\completelarge) \cdot T \, .
    \]

    For the second case, suppose that there are jobs $j \in \completelarge$ and $j' \in \completesets$ of opposing justification such that $p_j + p_{j'} > T$, so that they \emph{do not} fit next to each other.
    In this case, we have $H(\completesets\cup\completelarge) = 3$.
    We then rearrange $T < p_j + p_{j'} \leq \big(\frac56 + (k_L + k_M) \eps\big) T$ to obtain $k_L + k_M > \frac{1}{6 \eps}$.
    Since $k_L$, $k_M$, and $\frac{1}{6 \eps}$ are integers, we have $k_L + k_M \geq \frac{1}{6 \eps} + 1$.
    With this, we derive that
    \begin{align*}
        \alpha(\completesets\cup\completelarge)
        &> p_j + p_{j'} + \Big(\frac12 + (k_L - 1) \eps\Big) T + \Big(\frac13 + (k_M - 1) \eps\Big) T \\
        &> T + \Big(\frac56 + (k_L + k_M - 2) \eps\Big) T \\
        &\geq T + \Big(\frac{5}{6} + \Big(\frac{1}{6 \eps} - 1\Big) \eps\Big) T \\
        &= (2 - \eps) T = \Big(1 - \frac{\eps}{2}\Big) \frac23 \cdot 3 \cdot T = \Big(1 - \frac{\eps}{2}\Big) \frac23 \cdot H(\completesets\cup\completelarge) \cdot T \, . \qedhere
    \end{align*}
\end{proof}

In the analysis thus far, we have only concerned ourselves with complete sets.
We show now that this is justified because incomplete sets can contribute only an additive constant to the packing height, which is asymptotically negligible.

\begin{lemma}\label{lem:asymptotic-additive}
The total packing height of all incomplete sets together is at most $f(\eps) \coloneqq \frac{1}{\eps} + 30$.
\end{lemma}

\begin{proof}
Each complete set, no matter the (sub)class, has height at most~$3$ on its own.
Hence, every \emph{incomplete} set has height at most~$3$.
We now bound the maximum number of incomplete sets in the output of the algorithm by $g(\eps) \coloneqq \frac{1}{6 \eps} + \frac{1}{6 \eps} + 9 + 1 = \frac{1}{3 \eps} + 10$.
The lemma then follows because $f(\eps) = 3 \cdot g(\eps)$.
To this end, we upper bound the number of incomplete sets for each class individually.
The function~$g$ is then obtained by taking the sum of these bounds.
\begin{description}[font=\normalfont]
\item[Huge Jobs.]
Since a complete set consists of a single job, there are never any incomplete sets.
Thus, this case contributes~$0$ to~$g(\eps)$.

\item[Large Jobs.]
There is at most one incomplete set per subclass.
The subclass that permits the largest processing times is associated with the positive integer~$k$ such that $\frac{1}{2} + k \eps = \frac{2}{3}$, that is, $k = \frac{1}{6 \eps}$.
(Recall that we assume $\frac{1}{\eps}$ to be an integer divisible by~$6$.)
Hence, the overall number of possible subclasses is also~$\frac{1}{6 \eps}$, and so this case contributes~$\frac{1}{6 \eps}$ to~$g(\eps)$.

\item[Medium Jobs.]
There may be up to one incomplete set per subclass, and the subclass that permits the largest processing times is associated with the positive integer~$k$ such that $\frac{1}{3} + k \eps = \frac{1}{2}$, so $k = \frac{1}{6 \eps}$.
This means that there are $\frac{1}{6 \eps}$ possible subclasses.
Thus, this case contributes~$\frac{1}{6 \eps}$ to~$g(\eps)$, like the previous case.

\item[Small Jobs.]
There can be up to one incomplete set per subclass, and there are nine subclasses.
Consequently, the contribution to~$g(\eps)$ is~$9$.

\item[Tiny Jobs.]
Here, there is at most one incomplete set, and so the contribution to~$g(\eps)$ is~$1$.
\qedhere
\end{description}
\end{proof}

\subsubsection{Combining Everything}
We now have all the ingredients to bound the asymptotic competitive ratio of \cs.

\begin{theorem}\label{thm:cs-32eps}
    The asymptotic competitive ratio of \cs is at most $\frac32 + \eps_0$ for any $\eps_0 > 0$.
\end{theorem}

\begin{proof}
    Fix $\eps_0 \in (0, 1)$.
    We run \cs with any $0 < \eps \leq \frac{\eps_0}{0.75 + 0.5 \eps_0}$ such that $\frac{1}{\eps}$ is an integer multiple of $6$.
    By \Cref{lem:asymptotic-additive}, jobs in incomplete sets contribute at most $f(\eps) = \frac1\eps + 30$ to the packing height, which is a constant independent of $\opt(\jobs)$ and can thus be ignored from now on.
    Let $\mathcal{K}$ denote the jobs of the remaining packing, consisting only of complete sets.

    First, suppose that the instance does not contain any large jobs.
    Then, \cs is asymptotically $\frac32$-competitive by \cref{lem:asymptotic-area}, since $H(\mathcal{K}) \leq \frac32 \cdot \frac{\alpha(\mathcal{K})}{T} \leq \frac32 \opt(\jobs)$.

    Second, suppose that there are large jobs.
    We show that, as long as there are not ``too many'' large jobs, these can be assigned to complete sets of non-large jobs such that $H(\mathcal{K}) \leq \big(\frac32 + \eps_0\big) \cdot \frac{\alpha(\mathcal{K})}{T} \leq \big(\frac32 + \eps_0\big) \cdot \opt(\jobs)$.
    We start by assigning complete sets of large jobs to complete sets of small or tiny jobs.
    If we run out of large jobs, then \cs is asymptotically $\frac32$-competitive by \cref{lem:asympotic-small-and-tiny}, as $H(\mathcal{K}) \leq \frac32 \cdot \frac{\alpha(\mathcal{K})}{T} \leq \frac32 \opt(\jobs)$.
    Otherwise, we assign the remaining complete sets of large jobs to complete sets of medium jobs.
    If we run out of large jobs at this point, then \cs is asymptotically $\big(\frac32 + \eps_0\big)$-competitive by \cref{lem:asymptotic-medium}, as $H(\mathcal{K}) \leq \frac{3/2}{1 - \eps/2} \cdot \frac{\alpha(\mathcal{K})}{T} \leq \big(\frac32 + \eps_0\big) \cdot \frac{\alpha(\mathcal{K})}{T} \leq \big(\frac32 + \eps_0\big) \cdot \opt(\jobs)$.

    Finally, suppose that there are still complete sets of large jobs left that are not assigned to complete sets of non-large jobs.
    Then, \cref{obs:asymptotic-huge,lem:asympotic-small-and-tiny,lem:asymptotic-medium} ensure that the total height of wide jobs is at least $\frac{2}{3} H(\mathcal{K})$.
    Consequently, \cs is asymptotically $\frac32$-competitive because $H(\mathcal{K}) \leq \frac32 H(\wide) \leq \frac32 \opt(\jobs)$.
\end{proof}

\subsection{Lower Bound for Balancing Algorithms}

In this section, we show that any algorithm that assigns jobs to either left-justified or right-justified positions while maintaining an imbalance of at most one has a lower bound of $\frac{3}{2}$ on the asymptotic competitive ratio.
This is done by utilizing an adversary that generates jobs of specific processing times dependent on the position of the previously scheduled job in order to force specific incompatibilities between left- and right-justified jobs.
The key idea is to systematically generate large and medium jobs that have a nice optimal packing but can be given to an algorithm in an order such that, to maintain a balance, the jobs are forced to be placed in suboptimal positions.

The adversary works by iteratively alternating between generating pairs of medium jobs and pairs of large jobs, which have to be scheduled on a strip of width $T \coloneqq 1$.
When generating a job, a midpoint $s$ of an interval $[l,u] \subseteq \big[\frac{1}{3},\frac{1}{2}\big]$ is used to determine the processing time of the respective job.
For a medium job, the processing time is chosen to be $s$, while for a large job the processing time is chosen to be $1-s$.
The job is then given to the balancing algorithm, which places the job on either the left or right side of the strip.
Then, before generating the next job, the adversary updates their interval to either $[l,s]$ or $[s,u]$ depending on whether the job was placed on the left or right side of the strip, respectively.
A full description of the adversary can be found in \cref{alg:adv15lb}.

\begin{algorithm}
\caption{Adversarial job generation}\label{alg:adv15lb}
\DontPrintSemicolon
\KwIn{$l = 1/3$, $u = 1/2$, $K$}
\For{$K$ iterations}{
    \ForEach{$\mathit{class} \in [\mathrm{medium}, \mathrm{medium}, \mathrm{large}, \mathrm{large}]$}{
        $s \gets \frac{l + u}{2}$\tcc*{Compute midpoint}
        \If{$\mathit{class} = \mathrm{medium}$}{
            $p \gets s$
        }
        \ElseIf{$\mathit{class} = \mathrm{large}$}{
            $p \gets 1 - s$
        }
        $\ALG(p)$\tcc*{Send new job of processing time $p$}
        \If{$p$ placed on left side}{
            $u \gets s$
        }
        \ElseIf{$p$ placed on right side}{
            $l \gets s$
        }
    }
}
\end{algorithm}

Due to the specific processing times chosen for the jobs and the order in which they are generated, we can show the following relationship between large and medium jobs.

\begin{lemma}\label{obs:adv15lb}
For the jobs generated by \cref{alg:adv15lb}, the following holds:
\begin{itemize}
    \item 
    Any \emph{medium} job placed on the \emph{right} fits in a single row with any subsequent large job generated. 
    Any \emph{medium} job placed on the \emph{left} fits with no subsequent large job.
    \item 
    Any \emph{large} job placed on the \emph{right} fits with none of the subsequent medium jobs generated. 
    Any \emph{large} job placed on the \emph{left} fits with any subsequent medium job.
\end{itemize}
\end{lemma}
\begin{proof}
    Let $[l,u]$ be the current range that the adversary uses to determine the processing times of jobs.
    We denote the midpoint of this range by $s \coloneqq \frac{l+u}{2}$.
    By the adversary logic, the next job has processing time $s$ if it is a medium job, or $1-s$ if it is a large job.
    Once placed, the adversary updates their range to $[l,s]$ if the job was placed on the left, or to $[s,u]$ if it was placed on the right.
    
    Let $s^m$ and $1-s^\ell$ be the processing times that define a medium and a large job using midpoints~$s^m$ and~$s^\ell$, respectively.
    Since the rows of the strip have a width of $T = 1$, the jobs fit together if and only if
    \[
    s^m + (1-s^\ell) \le 1 \iff s^m \le s^\ell \, .
    \]
    That is, the midpoint $s^m$ defining the medium job must be at most the midpoint $s^\ell$ defining the large job.

    Consider two jobs $i$ and $j$, with $i < j$, where the indices represent the order of generation for the jobs.
    Let $[l_i,u_i]$, with $l_i < u_i$, be the range used by the adversary to determine the midpoint $s_i$ defining job $i$.
    After placement of job $i$, the adversary shrinks the range to $[l_i,s_i]$ if job $i$ was placed on the left, and to $[s_i,u_i]$ if $i$ was placed on the right.
    Additionally, since $l_i < u_i$ and $s_i = \frac{l_i+u_i}{2}$, the midpoint $s_i$ lies strictly inside $[l_i, u_i]$, namely $s_i \notin \{l_i,u_i\}$.
    Hence, any job $j$ generated after job $i$ is defined by a midpoint strictly inside the shrunken range, i.e.,  $s_j \in (l_i,s_i)$ or $s_j \in (s_i, u_i)$.
    Notably, this implies $s_i \neq s_j$ and that
     \[
    \text{$s_j < s_i$ if job $i$ is placed on the left,} \qquad \text{while $s_j > s_i$ if job $i$ is placed on the right.}
    \]
    
    Let a medium job $i$ be defined by the midpoint $s^m$ and a large job $j > i$ be defined by the midpoint~$s^\ell$.
    If $i$ is placed on the left, then $s^\ell < s^m$ and the jobs do not fit together.
    If instead $i$ is placed on the right, then $s^\ell > s^m$ and the jobs fit together.
    
    Similarly, let a large job $i$ be defined by the midpoint $s^\ell$ and a medium job $j > i$ be defined by the midpoint $s^m$.
    If $i$ is placed on the left, then $s^m < s^\ell$ and the jobs fit together.
    If instead $i$ is placed on the right, then $s^m > s^\ell$ and the jobs do not fit together.
\end{proof}

With this lemma in mind, and the fact that the algorithm forces an imbalance of at most one on the schedule of the jobs, we can show the desired lower bound.

\begin{lemma}
    Jobs generated by \cref{alg:adv15lb} can be scheduled in at most $2K + 1$ rows.
    A balancing algorithm schedules them in at least $3K$ rows.
\end{lemma}
\begin{proof}
    The adversary alternates between generating pairs of medium jobs $m$ and pairs of large jobs $\ell$.
    One job from each pair is then placed on the left and one job on the right.
    Let the sequence of generated jobs be denoted
    \[
    M_1, \ L_1, \ M_2, \ L_2, \ \dots, \ M_K, \ L_K \, ,
    \]
    where $M_i=\{m^0_{i-1}, m^T_i\}$ and $L_i=\{\ell^0_i, \ell^T_i\}$ for $i=1,\dots,K$, and let the superscripts $\cdot^0$ and $\cdot^T$ correspond to the job starting at $0$ and the job ending at $T$, respectively.
    Note that, after $K$ iterations, there are a total of $4K$ jobs generated, of which $2K$ are medium and $2K$ are large.

    \begin{figure}[ht]
      \centering
      \tikzset{
        shelfpic/.style={x=0.115\linewidth, y=6.4mm},
        shelf/.style={black, line width=.75pt},
        time line/.style={gray, line width=.5pt},
        time guide/.style={time line, dashed},
        job/.style={fill=col1!30, draw=col1},
        job med/.style={fill=col3!30, draw=col3},
        job off/.style={fill=gray!30, draw=gray},
        lT/.pic={\fill[job]      (0,0) rectangle (5.2,1);   \node at (2.6,.5)  {$\ell^T_i$};},
        l0/.pic={\fill[job]      (0,0) rectangle (4.7,1); \node at (2.35,.5) {$\ell^0_i$};},
        li/.pic={\fill[job off]      (0,0) rectangle (4.4,1); \node at (2.35,.5) {$\ell^0_{i-1}$};},
        m0/.pic={\fill[job med] (0,0) rectangle (3.5,1); \node at (1.5,.5) {$m^0_{i-1}$};},
        mi/.pic={\fill[job off] (0,0) rectangle (3,1); \node at (1.5,.5) {$m^0_{i}$};},
        mT/.pic={\fill[job med] (0,0) rectangle (2.67,1); \node at (1.33,.5) {$m^T_i$};},
        shelf frame/.pic={
          \foreach \level in {0,1,1.5,2.5,3,4}
            \draw[shelf] (0,\level) -- (8,\level);
          \foreach \x in {0,4,8}
            \draw[time guide] (\x,-.5) -- (\x,4);
          \draw[time line] (0,-1) -- (8,-1);
          \foreach \position/\labelText in {0/0,4/\frac{T}{2},8/T} {
            \draw[time guide] (\position,-1.1) -- (\position,-0.9);
            \node[text=gray, anchor=north] at (\position,-1.1) {$\labelText$};
          }
        },
      }
      \begin{subfigure}{0.4\textwidth}
        \begin{tikzpicture}[shelfpic]
          \pic at (2.8,3)   {lT};
          \pic at (0,1.5) {l0};
          \pic at (0,0)   {m0};
          \pic at (5.33,0) {mT};
          \pic {shelf frame};
        \end{tikzpicture}
        \caption{Balancing algorithm}
        \label{fig:lb-balance:balancing-vs-optimal:bal}
      \end{subfigure}
      \begin{subfigure}{0.4\textwidth}
        \begin{tikzpicture}[shelfpic]
          \pic at (0,3)   {l0};
          \pic at (5,3) {mi};
          \pic at (0,1.5)     {lT};
          \pic at (5.33,1.5)   {mT};
          \pic at (4.5,0) {m0};
          \pic at (0,0) {li};
          \pic {shelf frame};
        \end{tikzpicture}
        \caption{Optimal schedule}
        \label{fig:lb-balance:balancing-vs-optimal:opt}
      \end{subfigure}
      \caption{%
        Illustration of the schedule of medium and large jobs $M_i=\{m^0_{i-1}, m^T_i\}$ and $L_i=\{\ell^0_i, \ell^T_i\}$, for some iteration $i \in [K]$, produced by a balancing algorithm compared to an optimal schedule.
        For illustration purposes, the differences in widths of same-classified jobs are exaggerated to highlight the scheduling incompatibilities between jobs. 
        Note that the optimal schedule contains spillover jobs from other iterations, depicted in gray.
      }
      \label{fig:lb-balance:balancing-vs-optimal}
    \end{figure}
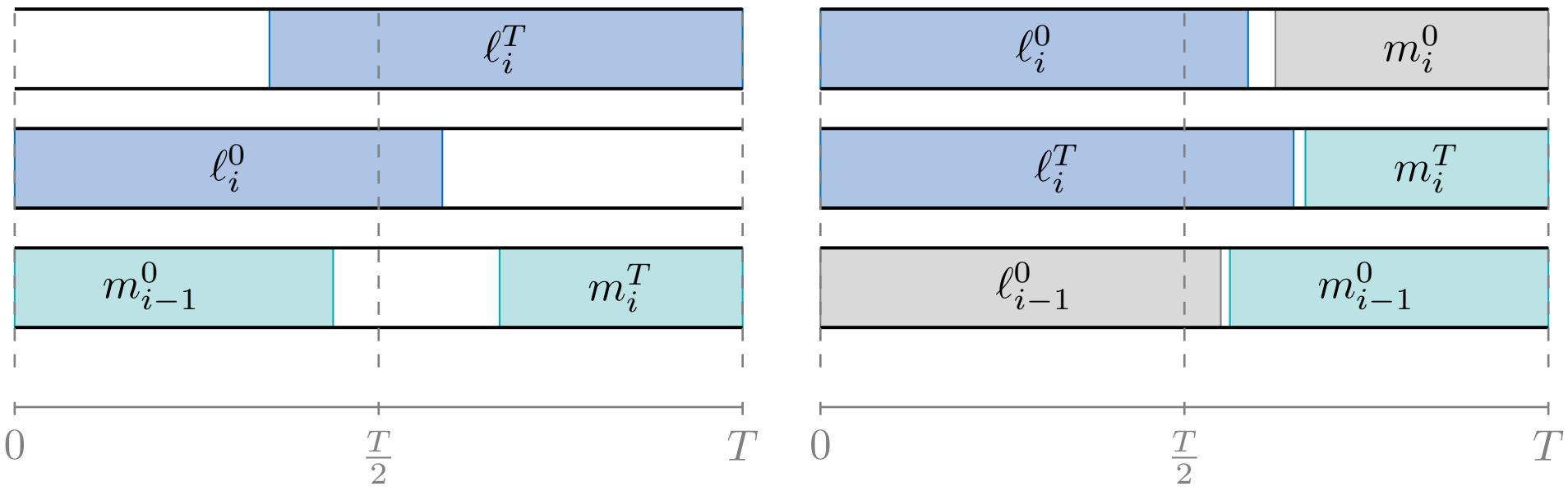

    \begin{description}[font=\normalfont]
    \item[Optimal Schedule.]
    Pair the jobs to create the following rows:
    \begin{align*}
    \{m^0_0\}& \\
    \{m^T_i, \ell^T_i\}&, \ i = 1,\dots, K \\
    \{m^0_j, \ell^0_j\}&, \ j = 1,\dots, K-1 \\
    \{\ell^0_K\}&
    \end{align*}
    The rows $\{m^0_0\}$ and $\{\ell^0_K\}$ consist of a single job each and fit without issue.
    By \cref{obs:adv15lb}, a medium job placed on the right fits with any following large job, so the row $\{m^T_i, \ell^T_i\}$ fits for any $i = 1,\dots, K$.
    By \cref{obs:adv15lb}, a large job placed on the left fits with any following medium job, so the row $\{\ell^0_j,m^0_j\}$ fits for any $ j = 1,\dots, K-1$.
    (Note that $m^0_j \in M_{j+1}$ and $m^0_j$ is therefore generated after both jobs in $L_j$.)
    Hence, each constructed row is feasible, and $1 + K + (K-1) + 1 = 2K+1$ rows have been used (see \cref{fig:lb-balance:balancing-vs-optimal:opt}). 
    
    \item[Algorithm's Schedule.]
    Consider the jobs generated by iteration $i \in [K]$, where $M_i=\{m^0_{i-1}, m^T_i\}$ and $L_i=\{\ell^0_i, \ell^T_i\}$.
    Since the jobs are given one by one, a balancing algorithm will construct the rows $\{m^0_{i-1}, m^T_i\}, \{\ell^0_i\}, \{\ell^T_i\}$, where each job is explicitly placed on either the left or right side of the row (see \cref{fig:lb-balance:balancing-vs-optimal:bal}).
    Now, by \cref{obs:adv15lb}, we can note that
    \begin{itemize}
        \item $m^T_i$ fits with $\ell^0_i$, and
        \item $m^0_{i-1}$ \emph{does not} fit with $\ell^T_i$.
    \end{itemize}
    
    As such, swapping $\ell^0_i$ and $m^0_{i-1}$ in the demand setting does not reduce the number of rows required for the schedule.
    Notably, by the design of $\ell^T_i$ and $m^0_{i-1}$, they never fit with any of the jobs of their respective other class generated afterward.
    However, the same property holds true for $\ell^T_j$ and $m^0_{j-1}$ for any $j\in 1, \dots, i$, causing $\ell^T_i$ and $m^0_{i-1}$ to not fit with any jobs of the respective other class generated before.
    Hence, no left-justified medium job will fit with any right-justified large job, and vice versa.
    Thus, the three-row requirement occurs for each of the $K$ iterations, resulting in a requirement of $3K$ rows overall.
    \qedhere
    \end{description}
\end{proof}

Note that, in the proof above, the interval $[l, u]$ used by the adversary can start arbitrarily narrow.
In particular, choosing $l$ and $u$ with $u - l \leq \eps$ enables the adversary to generate jobs such that \cs becomes indistinguishable from a balancing algorithm, and so the lower bound of $\frac{3}{2}$ also applies to the asymptotic competitive ratio of \cs.
Moreover, if we attempt to derandomize the asymptotically $1.455$-competitive algorithm by Smedira and Shmoys~\cite{smedira2022} by refining the classes of medium and large jobs into subclasses based on~$\eps$, the lower bound of $\frac{3}{2}$ also applies.

\section{Asymptotic Competitive Analysis: Online DSP}\label{sec:asymptotic}

In this section, we consider Demand Strip Packing, which is strictly more general as jobs can have varying energy demands.
We tackle the more general problem as follows:
We devise an algorithm called \sas that generalizes \cs to Demand Strip Packing.
In particular, we classify the jobs by their processing time as before.
For each (sub)class of non-tiny jobs, \sas now constructs a single \emph{complete sets of stacks}:
A complete set of slots is defined as before, but now \sas builds a \emph{stack} of jobs for each slot.
When a complete set is defined to have multiple slots, \sas balances the heights of the stacks in these slots by adding an arriving job to the stack of lowest height.
\begin{figure}
\centering
    \begin{subfigure}[t]{0.24\textwidth}
        \centering
         \resizebox{0.9\linewidth}{!}{
            \begin{tikzpicture}[x=1cm,y=.75cm,
            slot guide/.style={draw=black!35,thin,densely dotted},
            strip wall/.style={draw=black,line width=.65pt,line cap=round}]
                \begin{scope}
                    \stripguides
                    \blueBottomLeft
                    \blueBottomMiddle
                    \blueBottomRight
                    \stripwalls
                \end{scope}
                \begin{scope}[shift={(0,3.58)}]
                    \stripguides
                    \blueMiddleLeft
                    \blueMiddleMiddle
                    \blueMiddleRight
                    \stripwalls
                \end{scope}
                \begin{scope}[shift={(0,7.16)}]
                    \stripguides
                    \blueTopLeft
                    \blueTopRight
                    \stripwalls
                \end{scope}
        \end{tikzpicture}
        }
        \caption{}
    \end{subfigure}
    \begin{subfigure}[t]{0.24\textwidth}
    \centering
    \resizebox{0.9\linewidth}{!}{
        \begin{tikzpicture}[x=1cm,y=.75cm,
        slot guide/.style={draw=black!35,thin,densely dotted},
        strip wall/.style={draw=black,line width=.65pt,line cap=round}] 
        \begin{scope}[shift={(7.30,0)}]
            \itemstack{6}{-4}{col3}{.81/.72,.94/1.36,.77/2.17,1/2.76}     
            \stripguides
            \stripwalls
        \end{scope}
        \begin{scope}[shift={(7.30,3.58)}]
            \itemstack{0}{4}{col3}{.76/.58,.91/1.23,1/1.87,.82/2.40,.96/2.76}
            \stripguides
            \stripwalls
        \end{scope}
        \begin{scope}[shift={(7.30,7.16)}]
            \blueBottomLeft
            \blueBottomMiddle
            \blueBottomRight
            \removepartialitem{0}{2.76}{6}{3.05}
            \stripguides
            \stripwalls
        \end{scope}
        \begin{scope}[shift={(7.30,10.74)}]
            \blueMiddleLeft
            \blueMiddleMiddle
            \blueMiddleRight
            \removepartialitem{0}{2.76}{6}{3.05}
            \stripguides
            \stripwalls
        \end{scope}
        \begin{scope}[shift={(7.30,14.32)}]
            \itemstack{0}{4}{col3}{.85/.86,1/1.70,.77/2.30,.94/2.76}
            \blueTopRight
            \removepartialitem{0}{2.76}{6}{3.05}
            \stripguides
            \stripwalls
        \end{scope}
        \begin{scope}[shift={(7.30,17.90)}]
            \blueTopLeft
            \removepartialitem{0}{2.76}{6}{3.05}
            \itemstack{6}{-4}{col3}{.92/1.03,.76/2.06,1/2.76}
            \stripguides
            \stripwalls
        \end{scope}
        \end{tikzpicture}
        }
        \caption{}
    \end{subfigure}
    \caption{Extending \Cref{fig:packing-comparison:k34} to the notion of stacking jobs with processing times in $\big(\frac14T, \frac13T\big]$ on a complete set of slots in (a), making them uniform and pairing them with large jobs in (b).}
    \label{fig:placeholder} 
\end{figure}
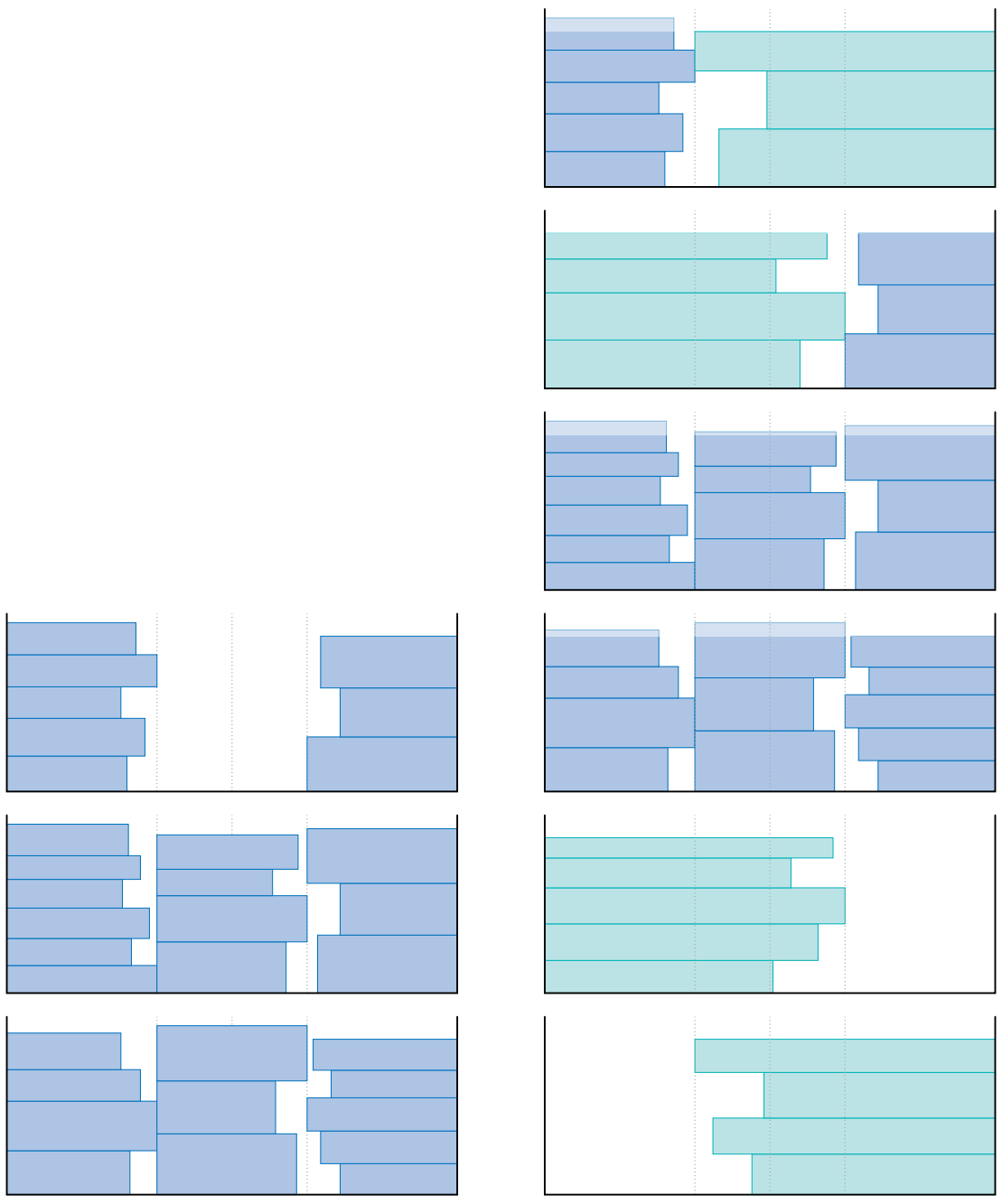

Tiny jobs, however, are packed into \emph{complete sets of shelves}.
For this purpose, we pass \sas a shelf-height parameter~$r \in \big[\frac{16}{17}, 1\big)$.
A complete set of shelves then consists of two shelves of the same height~$r^k$ for some $k \in \mathbb{Z}$.
These two shelves are filled with tiny jobs~$j$ such that $e_j \in (r^{k + 1}, r^k]$ as follows:
While tiny jobs fit into the first shelf, fill it from left to right.
Once a tiny cannot be added to first shelf without the total processing time of jobs in the shelf exceeding~$T$, create the second shelf with this tiny job.
This second shelf is filled \emph{from the left and from the right} while ensuring that no job is active in the middle third of the shelf, that is, in the time interval $\big[\frac{1}{3} T, \frac{2}{3} T\big)$.
Once a tiny job arrives that cannot be packed into the second shelf without violating this constraint, the two shelves form a complete set, and we start a new set of shelves starting with this job.

To simplify the analysis, we would like to assume that all stacks of a complete set have \emph{exactly} the same height:
We define a \emph{complete set of uniform stacks} as a set of stacks with equal height whose slots form a complete set of slots analogously to the previous notion of a complete set of jobs.
We remark that jobs can belong partially, i.e., cut horizontally, to complete sets of uniform stacks.
We justify the assumption later.

As we show, the analysis of the preceding section can be lifted to Demand Strip Packing with some care.
A crucial observation that we exploit is that a complete set of uniform stacks, when each stack is scaled to height~$1$, essentially behaves like a complete set of jobs in Minimum Peak Appointment Scheduling.
This then lets us apply lemmas of the preceding section to Demand Strip Packing.
We start with the bound on the area of complete sets.

\begin{lemma}\label{lem:asymptotic-dsp-area-small-medium}
Fix a subclass of small jobs or the class of medium jobs.
Let $Q$ be the (partial) jobs forming a complete set of uniform stacks.
Then,
\[\alpha(Q) \geq \frac{2}{3} H(Q) \cdot T \, .\]
\end{lemma}

\begin{proof}
Note that the proof of \cref{lem:asymptotic-area} obtains an analogous bound for complete sets of small or medium jobs using only the lower bound on a job's processing time that is guaranteed by the job's (sub)class; the actual processing time of the job is not used.
We may thus imagine scaling all energy demands of jobs in~$Q$ by a factor of $\frac{1}{q}$, where $q$ is the height of a single stack of~$Q$, so that every scaled stack now has height~$1$.
Each scaled stack can then be viewed as a single job, and the arguments of the proof of \cref{lem:asymptotic-area} carry over directly.
The lemma follows because rescaling the stacks back to their original height also multiplies their area by a factor of~$q$.
\end{proof}

Since tiny jobs in complete sets do not have fixed slots, there are no corresponding stacks.
Hence, we do not bound their area via a scaling argument.
Instead, we use that the shelf-height parameter~$r$ can be chosen close to~$1$ so that all jobs within a shelf have close to the same energy demand.
Our bound holds for any~$r \in \big[\frac{16}{17}, 1\big)$.

\begin{lemma}\label{lem:asymptotic-dsp-area-tiny}
Consider a set~$K$ of tiny jobs packed in a complete set of shelves of height~$r^k$.
Then, for $r \geq \frac{16}{17}$,
\[\alpha(K) \geq \frac{17}{12} r^{k+1} \cdot T \geq \frac{2}{3} H(K) \cdot T \, .\]
\end{lemma}

\begin{proof}
Fix a shelf-height exponent~$k \in \mathbb{Z}$.
Consider a complete set of shelves, each of height~$r^k$, and let $K$ denote the jobs in these shelves.
Since every tiny job of the second shelf did not fit into the first shelf, the total processing time of jobs in the first shelf must exceed $\big(1 - \frac{1}{12}\big) T = \frac{11}{12} T$.
Since the set of shelves is complete, there is some tiny job (packed elsewhere) that did not fit into the second shelf.
Hence, the total processing time of jobs in the second shelf is greater than $2 \big(\frac{1}{3} - \frac{1}{12}\big) T = \frac{1}{2} T$.
All jobs considered have an energy demand in $(r^{k + 1}, r^k]$, and so $\alpha(K) > \big(\frac{11}{12} + \frac{1}{2}\big) r^{k + 1} T = \frac{17}{24} r \cdot 2 r^k T \geq \frac{17}{24} r \cdot H(K) \cdot T$.
Recall that $r \geq \frac{16}{17}$.
Thus, $\alpha(K) > \frac{2}{3} H(K) \cdot T$.
\end{proof}

As before, huge jobs are easy to deal with; they have large area and their total energy demand is a lower bound on the height of any packing.

\begin{observation}\label{obs:asymptotic-dsp-huge}
Consider the stack of huge jobs, and let $Q$ denote the set of these jobs.
Then,
\[\alpha(Q) \geq \frac{2}{3} H(Q) \cdot T \, .\]
\end{observation}

When assigning large jobs to small jobs, we again argue via scaling.

\begin{lemma}\label{lem:asymptotic-dsp-small-large}
Fix a subclass of small jobs.
Let $Q$ be the (partial) jobs forming a complete set of uniform stacks, and let $\stackheight$ denote the height of one such stack.
Then, there is some $\ell \in \mathbb N$ (depending on $Q$) such that assigning a complete set of uniform height-$\ell \stackheight$ stacks of large jobs (if it exists) satisfies 
\[
    \alpha(Q \cup Q_L) \geq \frac23 \height(Q\cup Q_L)\cdot T \quad \text{and} \quad \height(Q\cup Q_L) \leq \frac32 \height(Q_L)\, , 
\]
where $Q_L$ is the set of (partial) large jobs in those two stacks.
\end{lemma}

\begin{proof}
Note that in the proof of \cref{lem:asympotic-small-and-tiny} we only used the lower and upper bound on their processing times guaranteed by their (sub)class.
Consequently, we can scale each stack of~$Q$ by a factor of~$\frac{1}{q}$, so that every scaled stack has height~$1$.
Then, each scaled stack can be viewed as a single job, and \cref{lem:asympotic-small-and-tiny} holds.
Scaling the stacks back, choosing $\ell$ guaranteed by \cref{lem:asympotic-small-and-tiny}, and using one left- and one right-justified stack of partial large jobs of height $\ell q$ proves the lemma. 
\end{proof}

Recall that the algorithm does not pack tiny jobs into stacks, but instead they are packed into shelves. 
We will analyze them separately in \cref{lem:asymptotic-dsp-tiny-large}.
We continue by considering medium jobs.
Here, we refine the analysis to generalize the bounds of the preceding section.

\begin{lemma}\label{lem:asymptotic-dsp-medium-large}
Let $0 < \eps \leq \frac12$ and let $Q$ be the (partial) jobs forming a complete set of uniform stacks of medium jobs, each stack having height~$q>0$.
Then, for each complete set of uniform height-$q$ stacks of large jobs (if it exists), we have
\[
    \alpha(Q \cup Q_L) \geq \Big(1 - \frac{\eps}{2}\Big) \frac{2}{3} \cdot H(Q \cup Q_L) \cdot T \quad \text{and} \quad 
    H(Q \cup Q_L) \leq \frac{3}{2} H(Q_L) \, ,
\]
where $Q_L$ is the set of (partial) large jobs in these stacks.
\end{lemma}

\begin{proof}
Let $Q^0$ be the subset of $Q$ of jobs starting at time~$0$, and let $Q^T$ be the subset of $Q$ of jobs ending at time~$T$.
We use $Q_L^0$ and $Q_L^T$ to denote the analogous subsets of~$Q_L$.

First, consider only the packing of~$Q_0$ and~$Q_L^T$.
Since the two corresponding stacks have height~$q$ each, we have $H(Q^0 \cup Q_L^T) \leq 2 q$.
However, some medium jobs of~$Q_0$ may fit next to some large jobs of~$Q_L^T$.
We set $s_1 \coloneqq 2 q - H(Q^0 \cup Q_L^T)$ to be the packing height \emph{saved} in consequence.
Note that $s_1 \leq q$.
Equivalently, $s_1$ is the total height where (partial) jobs of~$Q^0$ and~$Q_L^T$ fit next to each other.
We define $s_2 \coloneqq 2 q - H(Q^T \cup Q_L^0)$ analogously for~$Q^T$ and~$Q_L^0$.
Again, $s_2 \leq q$.

We now consider the overall packing of~$Q \cup Q_L$.
Since the jobs of~$Q^0$ fit next to the jobs of~$Q^T$, we have $H(Q \cup Q_L) \leq 3 q$.
However, we may obtain a stronger bound using the heights saved, $s_1$ and $s_2$:
\begin{equation}\label{eq:asymptotic-saved-heights}
H(Q \cup Q_L) \leq 3 q - \min \{s_1, s_2\} \, .
\end{equation}
As $H(Q_L) = 2 q$, it is immediate that $H(Q \cup Q_L) \leq \frac{3}{2} H(Q_L)$.
If $s_1 = s_2 = q$, then we are done because $H(Q \cup Q_L) = 2 q$, and so $\alpha(Q \cup Q_L) > 2(\frac{1}{3} + \frac{1}{2}) q T > \frac{4}{3} q T = \frac{2}{3} H(Q \cup Q_L) \cdot T$.
Hence, we continue under the assumption that $s_1 < q$ or $s_2 < q$.
In particular, this means that there are jobs~$j \in Q$ and~$j' \in Q_L$ of opposing justification such that $p_j + p_{j'} > T$.
This then implies that the jobs of~$Q$ and of~$Q_L$ belong to subclasses of medium and of large jobs, respectively, such that taking \emph{any} two jobs~$j \in Q$ and~$j' \in Q_L$ gives $p_j + p_{j'} > (1 - \eps) T$ (see the proof of \cref{lem:asymptotic-medium}).
Since all height not accounted for by $s_1$ nor by $s_2$ is due to jobs that do not fit next to each other (and thus have combined processing time exceeding~$T$), we obtain
\[\alpha(Q \cup Q_L) > (s_1 + s_2) \cdot (1 - \eps) T + (2 q - s_1 - s_2) T = (2 q - (s_1 + s_2) \eps) T \, .\]
Using that $s_1 + s_2 = \min \{s_1, s_2\} + \max \{s_1, s_2\} \leq \min \{s_1, s_2\} + q$, we get
\[\alpha(Q \cup Q_L) > ((2 - \eps) q - \eps \min \{s_1, s_2\}) T \, .\]
Comparing with \eqref{eq:asymptotic-saved-heights} then, for $\eps \leq \frac{1}{2}$, gives
\[\frac{\alpha(Q \cup Q_L)}{H(Q \cup Q_L)} > \frac{(2 - \eps) q - \eps \min \{s_1, s_2\}}{3 q - \min \{s_1, s_2\}} T \geq \frac{(2 - \eps) q}{3 q} T = \Big(1 - \frac{\eps}{2}\Big) \frac{2}{3} T \, . \qedhere\]
\end{proof}

For tiny jobs, we again assume $r$ to be large enough so that energy demands within a shelf are close to equal.
Recall that $r \geq \frac{16}{17}$.
For the next lemma, it in fact suffices to have $r \geq \frac{12}{17}$.

\begin{lemma}\label{lem:asymptotic-dsp-tiny-large}
Let $Q$ be a set of tiny jobs forming a complete set of shelves, where each shelf has height~$r^k$.
Then, for each complete set of uniform height $r^k$ stacks of (partial) large jobs, we have
\[
    \alpha(S \cup Q_L) \geq \frac{2}{3} \height(S \cup Q_L) \cdot T \quad \text{and} \quad \height(S \cup Q_L) \leq \frac{3}{2} \height(Q_L) \, ,
\]
where $Q_L$ is the set of (partial) large jobs in those two stacks.
\end{lemma}

\begin{proof}
Note that the middle third of the second shelf is unoccupied and recall that large jobs have processing time at most $\frac23 T$. 
Hence, combining the stacks of large jobs with the second shelf uses height at most $2 r^k$. 
Overall, we obtain $H(Q \cup Q_L) \leq 3 r^k = \frac32 H(Q_L)$.

By \cref{lem:asymptotic-dsp-area-tiny}, $\alpha(Q) \geq \frac{17}{12} r^{k+1} \cdot T$.
Since $\alpha(Q_L) > 2 \cdot \frac{1}{2} r^k T = r^k \cdot T$, we therefore have 
\[
    \alpha(Q \cup Q_L) > \frac{17}{12} r^{k+1} \cdot T + r^k T = \Big(\frac{17}{12} r + 1\Big) r^k \cdot T \geq \frac23 H(Q \cup Q_L) \cdot T
\]
for $r \geq \frac{12}{17}$. 
\end{proof}

It remains to justify our restriction to complete sets of \emph{uniform} stacks.
Consider a complete set of non-uniform stacks.
They can be made uniform by cutting all stacks horizontally at the height of the shortest stack.
We refer to the height lost due to cutting as \emph{excess}.
We show that this excess is constant-bounded and can thus be neglected, asymptotically.

\begin{lemma}\label{lem:asymptotic-dsp-excess}
The total excess stack height over all (sub)classes of non-tiny jobs is at most $\big(\frac{1}{\eps} + 27\big) e_{\max}$.
\end{lemma}

\begin{proof}
First, consider the stacks of one fixed (sub)class.
Since the algorithm balances their energy demands, the excess per stack is at most $e_{\max}$.
There may be up to three stacks on top of each other in a complete set, so the excess that accumulates when making the stacks uniform is at most $3 e_{\max}$.

Now, counting the (sub)classes analogously to the proof of \cref{lem:asymptotic-additive} (but now excluding tiny jobs) bounds the total excess stack height over all classes by $3 e_{\max} \cdot \big(\frac{1}{6 \eps} + \frac{1}{6 \eps} + 9\big) = \big(\frac{1}{\eps} + 27\big) e_{\max}$.
\end{proof}

Further, we can restrict our analysis to \emph{complete} sets of shelves.
The incomplete sets are insignificant, asymptotically.

\begin{lemma}\label{lem:asymptotic-dsp-incomplete-shelves}
The total packing height of incomplete sets of shelves is at most $\frac{2}{r - r^2} e_{\max}$.
\end{lemma}

\begin{proof}
There can be up to one incomplete set of shelves per shelf height~$r^k$.
Since such an incomplete set consists of at most two shelves, its packing height is at most $2 r^k$.
Summing over all possible shelf heights then gives the following upper bound on the total packing height of incomplete sets of shelves, where $k^*$ denotes the exponent of the largest shelf height $r^{k^*}$ used by the algorithm:
\[\sum_{i = k^*}^\infty 2 r^i = 2 r^{k^*} \sum_{i = 0}^\infty r^i = \frac{2 r^{k^*}}{1 - r} = \frac{2}{(1 - r)r} r^{k^* + 1} = \frac{2}{r - r^2} r^{k^* + 1} < \frac{2}{r - r^2} e_{\max} \, ,\]
where we use $r^{k^* + 1} < e_{\max}$ in the last step.
\end{proof}

Finally, we piece together all previous considerations to prove the main result of this section.

\begin{theorem}
The asymptotic competitive ratio of \sas is at most $\frac32 + \eps_0$ for any $\eps_0 \in \big(0,\frac12\big]$.
\end{theorem}

\begin{proof}
Fix $\eps_0 \in \big(0, \frac{1}{2}\big]$ and $r \in \big[\frac{16}{17}, 1\big)$.
We then run \sas with any $0 < \eps \leq \frac{\eps_0}{0.75 + 0.5 \eps_0} \leq \frac{1}{2}$ such that $\frac{1}{\eps}$ is an integer multiple of $6$.
For each subclass of small, medium, or large jobs, we assume that all stacks within the subclass have the same height.
This assumption is justified because, by \cref{lem:asymptotic-dsp-excess}, the excess stack height of all subclasses together is at most $\big(\frac{1}{\eps} + 27\big) e_{\max}$, which is constant for our purposes.
Further, we assume that there are no incomplete sets of shelves.
By \cref{lem:asymptotic-dsp-incomplete-shelves}, the total packing height of these incomplete sets is at most $\frac{2}{r - r^2} e_{\max}$, which is also constant, and so we can ignore them.

This leaves us with only complete sets of shelves and with at most one complete set of uniform stacks per subclass.
For the class of huge jobs, there is a single stack by construction.
Let $\mathcal{Q}$ denote the set of these remaining jobs in stacks and shelves.
There are no further jobs to consider.
We distinguish cases based on the height of the stacks of large jobs.

If there are no large jobs, then \sas is asymptotically $\frac32$-competitive by \cref{lem:asymptotic-dsp-area-small-medium,lem:asymptotic-dsp-area-tiny,obs:asymptotic-dsp-huge}, as $H(\mathcal{Q}) \leq \frac32 \cdot \frac{\alpha(\mathcal{Q})}{T} \leq \frac32 \opt(\jobs)$.
Assume instead that there are large jobs.
We first assign (partial) large jobs to small jobs via \cref{lem:asymptotic-dsp-small-large}.
If we run out of large jobs now, this ensures that \sas is asymptotically $\frac32$-competitive.
Otherwise, we assign (partial) large jobs to tiny jobs via \cref{lem:asymptotic-dsp-tiny-large}.
If we run out of large jobs, then \sas is asymptotically $\frac32$-competitive.

Should there be (partial) large jobs left, we assign them to medium jobs via \cref{lem:asymptotic-dsp-medium-large}.
Crucially, if we run out of large jobs at this stage, \sas is asymptotically $\big(\frac32 + \eps_0\big)$-competitive because $H(\mathcal{Q}) \leq \frac{3/2}{1 -  \eps/2} \cdot \frac{\alpha(\mathcal{Q})}{T} \leq \big(\frac32 + \eps_0\big) \cdot \frac{\alpha(\mathcal{Q})}{T} \leq \big(\frac32 + \eps_0\big) \cdot \opt(\jobs)$.
If there are still (partial) large jobs left that are unassigned, then the total height of wide jobs is at least $\frac{2}{3} H(\mathcal{Q})$, as ensured by \cref{obs:asymptotic-dsp-huge,lem:asymptotic-dsp-small-large,lem:asymptotic-dsp-tiny-large,lem:asymptotic-dsp-medium-large}.
Consequently, \sas is asymptotically $\frac32$-competitive in this case as well because $H(\mathcal{Q}) \leq \frac32 H(\wide) \leq \frac32 \opt(\jobs)$.
\end{proof}

\section*{AI Declaration}
Based on our algorithm and our analysis in~\cite{BruchholdEMRV26}, the main idea for the stronger analysis of the upper bound in \Cref{sec:absolute} was found by Claude Opus 5.5. 
Without further assistance of AI tools, we built on this idea to derive the proof of the upper bound presented here. 
For the lower bound, Claude assisted in deriving the idea, and we wrote the proof without further help. 
The upper bounds in \Cref{sec:mpas,sec:asymptotic} were found without the help of AI tools. 
We checked all results presented here and assume full responsibility for their correctness. 

\bibliographystyle{plainurl}
\bibliography{dsp-references}
\end{document}